\pdfoutput=1

\documentclass[a4paper,11pt]{article}
\usepackage{jinstpub}
\makeatletter
\gdef\@fpheader{Prepared for submission to JINST\hfill FERMILAB-PUB-26-0842-PPD}
\makeatother

\newif\ifreview
\reviewfalse
\ifreview
\usepackage{lineno}
\linenumbers
\fi

\usepackage{booktabs}
\usepackage{siunitx}
\usepackage{multirow}
\usepackage{xspace}
\usepackage{xcolor}
\usepackage{graphicx}
\usepackage{microtype}
\usepackage{tikz}
\usepackage{placeins}

\usetikzlibrary{positioning, arrows.meta, fit, backgrounds, calc}
\DeclareSIUnit{\MeVc}{\text{MeV/}c}
\DeclareSIUnit{\keVc}{\text{keV/}c}

\newtheoremstyle{tight}{4pt}{4pt}{\itshape}{}{\bfseries}{.}{ }{}
\theoremstyle{tight}
\newtheorem{finding}{Finding}
\newtheorem{proposition}{Proposition}

\newcommand{\uvec}[1]{\hat{#1}}
\newcommand{\urho}{\uvec{\rho}}
\newcommand{\uphi}{\uvec{\varphi}}
\newcommand{\uw}{\uvec{w}}
\newcommand{\ud}{\uvec{u}}
\newcommand{\un}{\uvec{n}}
\newcommand{\ut}{\uvec{t}}
\newcommand{\uzeta}{\uvec{\zeta}}
\newcommand{\uz}{\uvec{z}}

\newcommand{\res}{\vec{\delta}}
\newcommand{\resrho}{\delta_{\rho}}
\newcommand{\resphi}{\delta_{\varphi}}
\newcommand{\resu}{\delta_{u}}

\newcommand{\score}{\sigma_{\mathrm{core}}}
\newcommand{\scorerho}{\sigma_{\mathrm{core},\rho}}
\newcommand{\scorephi}{\sigma_{\mathrm{core},\varphi}}
\newcommand{\mcorerho}{\mu_{\mathrm{core},\rho}}
\newcommand{\mcorephi}{\mu_{\mathrm{core},\varphi}}
\newcommand{\qsf}{q_{68}}
\newcommand{\qnf}{q_{95}}
\newcommand{\qsfrho}{q_{68,\rho}}
\newcommand{\qnfrho}{q_{95,\rho}}
\newcommand{\qsfphi}{q_{68,\varphi}}
\newcommand{\qnfphi}{q_{95,\varphi}}
\newcommand{\Omegastar}{\Omega^{\ast}}

\newcommand{\pT}{p_{\mathrm{T}}}
\newcommand{\dpT}{\Delta \pT}
\newcommand{\sdpT}{\sigma(\dpT)}
\newcommand{\dRR}{\Delta R / R}
\newcommand{\sperp}{\sigma_{\perp}}
\newcommand{\sperpeff}{\sigma_{\perp,\mathrm{eff}}}
\newcommand{\sMS}{\sigma_{\mathrm{MS}}}

\newcommand{\Kcomp}{K}
\newcommand{\Dtar}{D}
\newcommand{\mubar}{\bar{\vec{\mu}}}
\newcommand{\sfloor}{\sigma_{\mathrm{floor}}}

\newcommand{\Loss}{\mathcal{L}}
\newcommand{\Hclass}{\mathcal{H}}
\newcommand{\gx}{g_{x}}
\newcommand{\gy}{g_{y}}

\newcommand{\Rstraw}{R_{\mathrm{straw}}}
\newcommand{\tzero}{t_{0}}
\newcommand{\ttil}{\tilde{t}}
\newcommand{\dt}{\Delta t}
\newcommand{\ToT}{\mathrm{ToT}}
\newcommand{\uid}{\texttt{straw\_uid}\xspace}
\newcommand{\impact}{b}
\newcommand{\qmis}{q}
\newcommand{\Acost}{A_{\mathrm{W}}}

\newcommand{\KinKal}{\textsc{KinKal}\xspace}
\newcommand{\MDC}{MDC2020\xspace}
\newcommand{\PyTorch}{\textsc{PyTorch}\xspace}
\newcommand{\TensorFlow}{\textsc{TensorFlow}\xspace}

\title{Symmetry structure and geometry-agnostic supervised reconstruction of
straw-tracker hit positions}

\author[a, 1]{M. Faraz Samavat,\note{Corresponding author.}}
\author[a]{Dalton G. Myers,}
\author[b]{Cole E. Kampa}
\author[a]{and Kenneth J. Heller}

\affiliation[a]{School of Physics and Astronomy, University of Minnesota,\\
                116 Church Street SE, Minneapolis, MN 55455, USA}
\affiliation[b]{Division of Physics, Mathematics and Astronomy,
                California Institute of Technology, \\
                1200 East California Boulevard, Pasadena, CA 91125, USA }

\emailAdd{samav008@umn.edu}

\abstract{%
The configuration of a tracking apparatus and its readout imposes symmetries that the
mathematical language of groups describes. Each such group acts on the observation
space of raw detector signals and on the target space of reconstructed quantities. The
transformation laws of these two spaces dictate which components of a machine-learning
reconstruction can resolve which symmetries, whatever the detector. Two group actions
on the readout of a straw tracker, however, lead to opposite consequences.

Firstly, the unknown event start time translates the raw end times without moving the
regression target. We prove that a start-time-free pair of timing features forms a
maximal invariant of this translation. Conversely, the left--right drift reflection
moves the regression target without changing a single straw's readout. We prove that
the resulting ambiguity survives every reparameterization of the input or the target.
Breaking it falls to an architecture that reaches the other hits of the event and to a
loss that models the conditional probability of the target.

We demonstrate both results on simulated conversion-electron tracks in the Mu2e straw
tracker. The reconstruction receives the straw readout and channel identifiers and no
geometry information. Removing the start-time redundancy narrows the core width along
the drift direction by $(9.7 \pm 3.5)\%$ and halves the hits reconstructed more than
$\SI{50}{\milli\meter}$ from their true position. Over twelve trainings the radial
residual has a core width of $\SI{1.46 \pm 0.16}{\milli\meter}$, or
$\SI{58 \pm 6}{\percent}$ of a straw radius. With each hit weighted by the squared
displacement that a wrong side would cause, the reconstruction places
$\SI{73.4 \pm 2.0}{\percent}$ of hits on the correct side. Under the same weighting,
any reconstruction that reads one straw at a time places about $\SI{50}{\percent}$ of
them there.
}


\newcommand{\seriesnote}{This paper opens a pair. It lays the foundations and measures
the hit-level performance. A companion paper, now in preparation, decomposes the output
of the resulting reconstruction and tests an event-level objective.}

\notoc

\begin{document}
\maketitle
\flushbottom

\section{Introduction}
\label{sec:intro}

In a straw tracker, momentum comes from the curvature of a track through the apparatus,
and curvature comes from hit positions. Each straw returns two leading-edge times and
two time-over-threshold values. Measured from the event start, the mean of the two
times gives the distance of closest approach to the sense wire through a calibrated
time-to-distance relation, and their difference gives a coordinate along it. A drift
radius $\impact$ is unsigned. The trajectory passes on one side of the wire or the
other, and nothing in a single straw's readout distinguishes the two, so every hit is
born as a doublet separated by up to $2\Rstraw = \SI{5}{\milli\meter}$
(figure~\ref{fig:doublet}).

Conventional reconstruction resolves that doublet inside a track fit, using a survey of
wire positions and alignment constants maintained as the detector moves during running.
We ask what a learned reconstruction recovers when given only what the electronics
produce and what the readout combinatorics asserts, namely the two end times reduced to
a $\tzero$-invariant form, the two time-over-threshold values and integer identifiers
for the plane and the straw. The targets are the transverse coordinates $(x,y)$ of the
true hit position. More broadly, the aim is a symmetry-led machine-learning methodology
that regresses a physical target directly from raw detector readouts with no geometry
supplied, portable in principle to other detectors.

This paper takes the first step toward that aim. We have chosen to implement and
quantify our investigation in the context of the Mu2e experiment at Fermilab, which
searches for the coherent neutrinoless conversion
$\mu^{-}N \to e^{-}N$~\cite{Mu2e:TDR}. The signature is a monoenergetic electron at
$\SI{104.97}{\mega\electronvolt}$ above a steeply falling background from muon decay in
orbit, and separating the two requires a momentum resolution better than
$\SI{180}{\keVc}$~\cite{Mu2e:TDR}.

A learned reconstruction has three levers, the representations $\gx$ and $\gy$ of input
and target, the hypothesis class $\Hclass$ and the objective $\Loss$, and the
organizing question of this paper is which lever reaches which difficulty. When the
difficulty is a symmetry the answer follows from how the observation and the target
transform, without any experiment. Table~\ref{tab:groups} sets out the five group
actions in play, two of which are central here.

The favorable case is the unknown event start time. It translates both end times while
leaving the true hit position alone, so a representation can quotient it out and lose
nothing that a $\tzero$-invariant estimator could use. The unfavorable case is the
drift reflection. Mirroring a track about the wire leaves a single straw's readout
unchanged and moves the target, and for a flux symmetric about the wire the mirrored
track is as likely as the original, so the ambiguity sits in $p(y \mid \vec{x})$,
surviving every $\vec{x}$ reparameterization, invertible or not. A rotation of the
laboratory axes leaves the readout unchanged and moves the target, but it creates no
new event and constrains only the target map.

\seriesnote{}

Two claims are made and defended here.

\begin{enumerate}
\item The $\tzero$ translation is removed exactly by a quotient which is a maximal
invariant (section~\ref{sec:timing}). Measured over twelve trainings of each
representation, the quotient narrows the core width along the drift direction by
$(9.7 \pm 3.5)\%$ and halves the hits reconstructed more than $\SI{50}{\milli\meter}$
from their true position, both resolved (section~\ref{sec:bought:timing}). The core
width along the wire moves by $3\%$, inside the scatter between trainings. The drift
reflection is irreducible by any reparameterization of input or target, proved in
section~\ref{sec:formulation}, and the ablation of section~\ref{sec:ablation} agrees.

\item The left--right ambiguity is a measured drift-direction cost, invisible to the
delivered density. With each hit weighted by the squared displacement that a wrong side
would cause, the reconstruction places $\SI{73.4 \pm 2.0}{\percent}$ of hits on the
correct wire side. Direct counting places $\SI{66.7 \pm 1.7}{\percent}$ there. In the
drift-direction ablation, supplying the true sign improves momentum resolution by a
factor of $1.97 \pm 0.24$, and weighting the straw-projected circle fit by the
predicted drift-direction width does not improve it (sections~\ref{sec:results}
and~\ref{sec:discussion}).
\end{enumerate}

Two findings support these throughout. The reconstruction demonstrably draws on the
other hits of each event, assigning the drift side correctly more often than any
single-straw reconstruction can (section~\ref{sec:results}). Furthermore, the
run-to-run reproducibility of the delivered configuration is empirically quantified,
setting the resolution of the comparisons made in it (section~\ref{sec:bought:seeds}).

\paragraph{Related work.}
Graph and transformer architectures exist for track
finding~\cite{Farrell:2018, Amrouche:2020, VanStroud:2024}, particle-flow
reconstruction~\cite{Pata:2021, DiBello:2021} and grid-free multi-object
reconstruction~\cite{Kieseler:2020}, and drift detectors have been addressed for track
classification~\cite{Kuchera:2019}. These treat geometry as a known input, as node
positions or as calibrated hit coordinates, and predict higher-level objects. Closer to
this problem, a network regressing track slopes from straw drift
times~\cite{Denby:1990} showed non-Gaussian tails later traced to the left--right
ambiguity~\cite{Ligeiro:2013}, and a Mu2e network regresses the drift radius, invariant
under the reflection, given the track angle~\cite{Nguyen:2024}. This problem instead
regresses per-hit positions, on which the reflection acts, at the lowest level of the
chain with the geometry withheld.

\paragraph{Scope.}
The Mu2e production reconstruction, which fits tracks with an extended Kalman filter,
already meets the requirements of the experiment in simulation~\cite{Mu2e:KinKal}; this
work does not and is not offered as a competitor. Where a reference point is needed, we
build one internally from a context-free null on the same events. The contribution is
the decision rule for which lever reaches which difficulty, the proof behind it, and
the measured price of the difficulty it identifies.

\begin{table}[!htbp]
\centering\small
\caption{The group actions that organize this work, and how each is resolved.
``Invariant'' (i) means the object is unchanged by the action, ``equivariant'' (e) that
it transforms with it (sections in parentheses).}
\label{tab:groups}
\begin{tabular}{l l l p{4.8cm}}
\toprule
Group & Acts on & Input / Target & Resolution \\
\midrule
$(\mathbb{R},+)$, time translation & raw end times & e / i
  & quotient to $(\ttil, \dt)$, exactly (\ref{sec:timing}) \\
$SO(2)$, frame rotation & the laboratory axes & i / e
  & Schur forces a conformal scaler (\ref{sec:representation:scaling}) \\
$C_{3}$, panel rotation & wire positions & e / e
  & favors a joint identifier table (\ref{sec:model:topology}) \\
$\mathbb{Z}_{2}$, drift reflection & positions about one wire & i / e
  & irreducible by $\gx$ or $\gy$; needs the other hits of the event
    (\ref{sec:formulation}) \\
$\prod_{k} S_{n_{k}}$, within-plane & the hit sequence & e / e
  & broken by the architecture (\ref{sec:model:sequence}) \\
\bottomrule
\end{tabular}
\end{table}

\section{The tracker, the measurement, and the data}
\label{sec:detector}

\subsection{Geometry as combinatorics}
\label{sec:detector:geometry}

The tracker comprises $36$ planes of $6$ panels of $96$ straws, for
$36 \times 6 \times 96 = 20\,736$ straws in total~\cite{Mu2e:tracker}. Panels alternate
between the two faces of a plane. Within a panel the straws are parallel chords rather
than arcs, arranged in two layers, and the layer index satisfies
$\mathrm{layer} = \mathrm{straw} \bmod 2$ exactly.

This structure is what allows the channel identifiers to stand in for a geometry file
along $z$. Within a fixed $(\text{plane}, \text{panel}, \text{layer})$, $z$ departs
from its layer position by the hit's depth offset, which stays within $\pm\Rstraw$. The
tracker therefore holds only $36 \times 6 \times 2 = 432$ layer positions, and $z$ is a
function of those three indices up to that offset. Only the transverse position must be
learned, which is why the regression targets are two-dimensional ($\Dtar = 2$).

\subsection{What a straw measures}
\label{sec:detector:measurement}

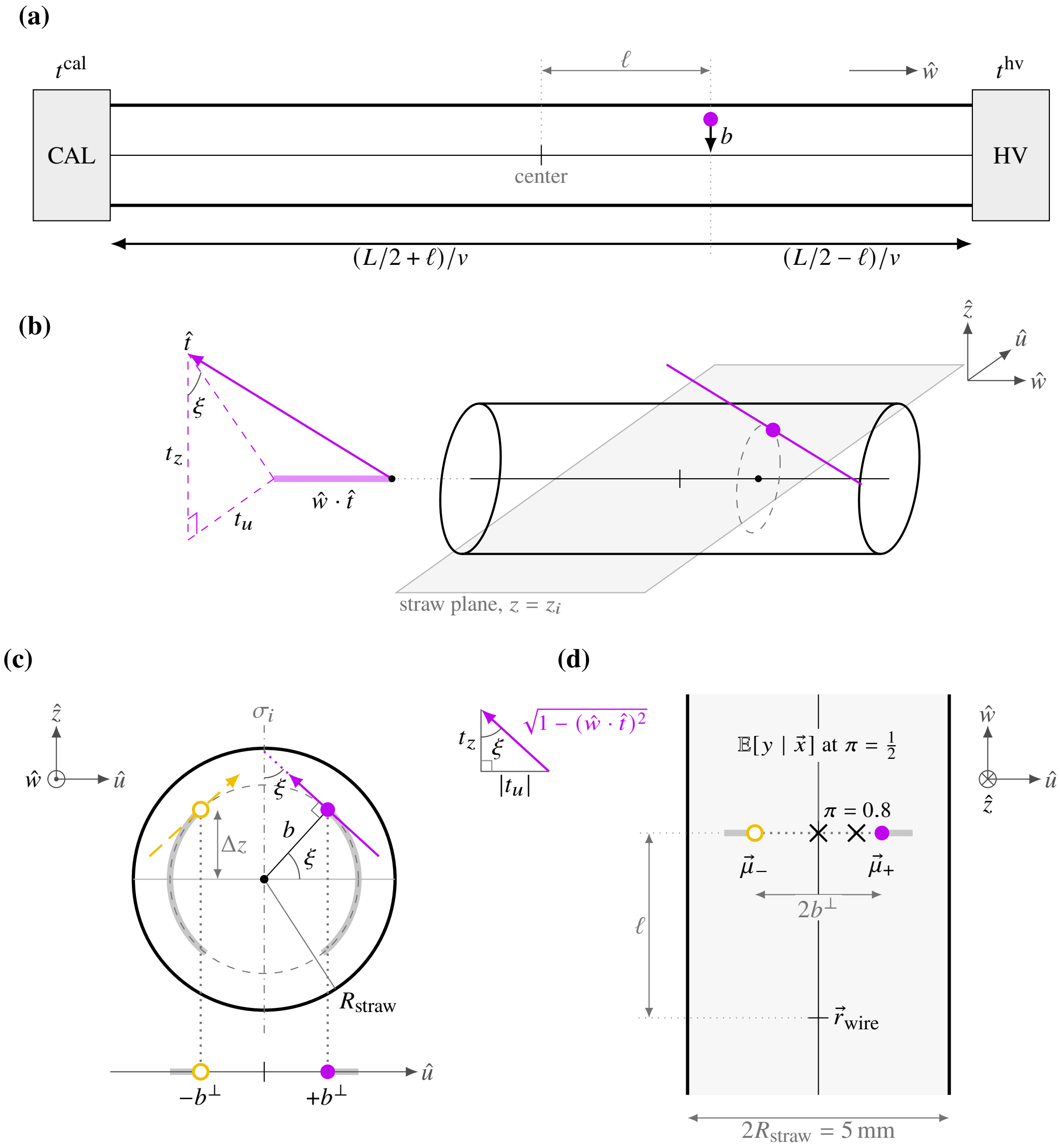
\begin{figure}[tbp]
\centering
\definecolor{paperpurple}{HTML}{BF04EF}
\definecolor{papergold}{HTML}{EFBF04}
\colorlet{hitcol}{paperpurple}
\colorlet{mircol}{papergold}
\begin{tikzpicture}[
  x = 1mm, y = 1mm,
  font = \small,
  wall/.style   = {very thick},
  tube/.style   = {thick},
  wire/.style   = {thin},
  orbit/.style  = {dashed, black!55},
  mirror/.style = {dash dot, black!55},
  drop/.style   = {dotted, thick, black!55},
  extn/.style   = {dotted, black!45},
  allow/.style  = {line width = 2.4pt, black!22},
  plane/.style  = {fill = black!4, draw = black!30, thin},
  track/.style  = {thick, hitcol},
  mtrack/.style = {thick, mircol, dash pattern = on 2.2mm off 1.2mm},
  comp/.style   = {dashed, hitcol},
  along/.style  = {line width = 2.4pt, hitcol!45},
  hit/.style    = {circle, fill = hitcol, inner sep = 0pt, minimum size = 1.9mm},
  ghost/.style  = {circle, draw = mircol, line width = 1.1pt, fill = white,
                   inner sep = 0pt, minimum size = 1.9mm},
  endbox/.style = {draw, fill = black!7, align = center, inner sep = 1pt,
                   font = \footnotesize},
  flow/.style = {-{Latex[length = 2mm, width = 1.6mm]}, thick},
  head/.style = {-{Latex[length = 2mm, width = 1.6mm]}},
  axis/.style = {-{Latex[length = 1.6mm, width = 1.3mm]}, black!70},
  dimn/.style = {{Latex[length = 1.3mm, width = 1.1mm]}-{Latex[length = 1.3mm,
                 width = 1.1mm]}, black!55},
  lab/.style  = {font = \scriptsize, black!55, inner sep = 1pt},
  sym/.style  = {font = \footnotesize, inner sep = 1pt},
  tag/.style  = {font = \small\bfseries, anchor = north west, inner sep = 0pt},
  pics/outof/.style = {code = {
      \draw[black!70] (0,0) circle[radius = 1.1mm];
      \fill[black!70] (0,0) circle[radius = 0.3mm];}},
  pics/into/.style  = {code = {
      \draw[black!70] (0,0) circle[radius = 1.1mm];
      \draw[black!70] (-0.75,-0.75) -- (0.75,0.75) (-0.75,0.75) -- (0.75,-0.75);}}
]

\pgfmathsetmacro{\tzabs}{0.62}
\pgfmathsetmacro{\crossang}{60}
\pgfmathsetmacro{\stval}{sqrt(1 - \tzabs*\tzabs)}
\pgfmathsetmacro{\twval}{-\stval*cos(\crossang)}
\pgfmathsetmacro{\tuval}{-\stval*sin(\crossang)}
\pgfmathsetmacro{\nrmval}{sqrt(1 - \twval*\twval)}
\pgfmathsetmacro{\cxi}{\tzabs/\nrmval}
\pgfmathsetmacro{\sxi}{-\tuval/\nrmval}
\pgfmathsetmacro{\xiangle}{atan2(\sxi, \cxi)}
\pgfmathsetmacro{\ximax}{acos(\tzabs)}

\pgfmathsetmacro{\strawR}{17}
\pgfmathsetmacro{\driftb}{0.72*\strawR}
\pgfmathsetmacro{\bperp}{\driftb*\cxi}
\pgfmathsetmacro{\deltaz}{\driftb*\sxi}
\pgfmathsetmacro{\bgap}{\tzabs*\driftb}

\pgfmathsetmacro{\aR}{6.5}
\pgfmathsetmacro{\aL}{56}
\pgfmathsetmacro{\aell}{22}
\pgfmathsetmacro{\ab}{0.72*\aR}

\node[tag] at (-\aL - 12, \aR + 13) {(a)};

\draw[wall] (-\aL,  \aR) -- (\aL,  \aR);
\draw[wall] (-\aL, -\aR) -- (\aL, -\aR);
\draw[wire] (-\aL, 0) -- (\aL, 0);
\node[endbox, minimum width = 10mm, minimum height = {2*\aR*1mm + 4mm}]
      (cal) at (-\aL - 5, 0) {CAL};
\node[endbox, minimum width = 10mm, minimum height = {2*\aR*1mm + 4mm}]
      (hv)  at ( \aL + 5, 0) {HV};
\node[sym, above = 1mm of cal] {$t^{\mathrm{cal}}$};
\node[sym, above = 1mm of hv]  {$t^{\mathrm{hv}}$};

\draw (0, -1.3) -- (0, 1.3);
\draw[extn] (0, 1.3)      -- (0, \aR + 6);
\draw[extn] (\aell, \ab)  -- (\aell, \aR + 6);
\draw[dimn] (0, \aR + 4.5) -- node[sym, above] {$\ell$} (\aell, \aR + 4.5);
\node[lab, anchor = north] at (0, -1.6) {center};

\draw[flow] (\aell, \ab) -- (\aell, 0.25);
\node[sym, anchor = west] at (\aell + 0.8, 0.55*\ab) {$\impact$};
\node[hit] at (\aell, \ab) {};

\draw[extn] (\aell, 0) -- (\aell, -\aR - 6.5);
\draw[flow] (\aell, -\aR - 5) -- node[sym, below] {$(L/2 + \ell)/v$} (-\aL, -\aR - 5);
\draw[flow] (\aell, -\aR - 5) -- node[sym, below] {$(L/2 - \ell)/v$} ( \aL, -\aR - 5);

\draw[axis] (\aL - 16, \aR + 4.5) -- (\aL - 7, \aR + 4.5)
      node[sym, right] {$\uw$};

\begin{scope}[shift = {(18, -42)}]
\begin{scope}[x = {(17mm, 0mm)}, y = {(7.14mm, 5.1mm)}, z = {(0mm, 17mm)}]

\pgfmathsetmacro{\bR}{0.55}
\pgfmathsetmacro{\bb}{0.72*\bR}
\pgfmathsetmacro{\bL}{1.6}
\pgfmathsetmacro{\bell}{0.6}
\pgfmathsetmacro{\bO}{-2.2}
\pgfmathsetmacro{\bT}{2.3}
\pgfmathsetmacro{\bsil}{atan2(17, 5.1)}

\node[tag] at (-5.06, 0, 1.25) {(b)};

\draw[plane] (-0.95, -2.9, 0) -- (0.95, -2.9, 0) -- (0.95, 2.9, 0)
             -- (-0.95, 2.9, 0) -- cycle;
\node[lab, anchor = north west] at (-0.95, -2.9, 0) {straw plane, $z = z_{i}$};

\foreach \wend in {-\bL, \bL} {
  \draw[tube] plot[domain = 0:360, samples = 73, variable = \th]
        (\wend, {\bR*cos(\th)}, {\bR*sin(\th)});
}
\draw[tube] (-\bL, {\bR*cos(\bsil)}, {\bR*sin(\bsil)})
         -- ( \bL, {\bR*cos(\bsil)}, {\bR*sin(\bsil)});
\draw[tube] (-\bL, {-\bR*cos(\bsil)}, {-\bR*sin(\bsil)})
         -- ( \bL, {-\bR*cos(\bsil)}, {-\bR*sin(\bsil)});
\draw[wire] (-\bL, 0, 0) -- (\bL, 0, 0);
\draw (0, 0, -0.07) -- (0, 0, 0.07);

\coordinate (H) at (\bell, {\bb*\cxi}, {\bb*\sxi});
\draw[orbit] plot[domain = 0:360, samples = 73, variable = \th]
      (\bell, {\bb*cos(\th)}, {\bb*sin(\th)});
\fill (\bell, 0, 0) circle[radius = 0.45mm];
\draw[track] ($(H) + (-1.0*\twval, -1.0*\tuval, -1.0*\tzabs)$)
          -- ($(H) + (1.2*\twval, 1.2*\tuval, 1.2*\tzabs)$);
\node[hit] at (H) {};

\coordinate (O)  at (\bO, 0, 0);
\coordinate (A1) at (\bO + \bT*\twval, 0, 0);
\coordinate (F)  at (\bO + \bT*\twval, \bT*\tuval, 0);
\coordinate (T)  at (\bO + \bT*\twval, \bT*\tuval, \bT*\tzabs);
\draw[extn] (-\bL, 0, 0) -- (O);
\draw[along] (O) -- (A1);
\draw[comp]  (A1) -- (F) -- (T);
\draw[comp]  (A1) -- (T);
\draw[hitcol] ($(F) + (0, 0.16, 0)$) -- ($(F) + (0, 0.16, 0.16)$)
              -- ($(F) + (0, 0, 0.16)$);
\draw[flow, hitcol] (O) -- (T);
\fill (O) circle[radius = 0.45mm];

\node[sym, anchor = south]      at (T) {$\ut$};
\node[sym, anchor = east]       at ($(F)!0.45!(T)$) {$t_{z}$};
\node[sym, anchor = north west] at ($(A1)!0.5!(F)$) {$t_{u}$};
\node[sym, anchor = north]      at ($(O)!0.5!(A1) + (0, 0, -0.06)$) {$\uw\cdot\ut$};

\draw[black!70] plot[domain = 0:\xiangle, samples = 25, variable = \th]
      ({\bO + \bT*\twval}, {\bT*\tuval + 0.32*sin(\th)}, {\bT*\tzabs - 0.32*cos(\th)});
\node[sym] at ({\bO + \bT*\twval}, {\bT*\tuval + 0.52*sin(0.5*\xiangle)},
      {\bT*\tzabs - 0.52*cos(0.5*\xiangle)}) {$\xi$};

\draw[axis] (2.2, 0, 0.75) -- (2.65, 0, 0.75) node[sym, right] {$\uw$};
\draw[axis] (2.2, 0, 0.75) -- (2.2, 0.8, 0.75) node[sym, above right] {$\ud$};
\draw[axis] (2.2, 0, 0.75) -- (2.2, 0, 1.20) node[sym, above] {$\uz$};

\end{scope}
\end{scope}

\begin{scope}[shift = {(-36, -94)}]

\pgfmathsetmacro{\tlo}{9}
\pgfmathsetmacro{\thi}{7}

\node[tag] at (-34, 30) {(c)};

\draw[allow] (-\ximax:\driftb) arc[start angle = -\ximax,
      end angle = \ximax, radius = \driftb mm];
\draw[allow] (180 - \ximax:\driftb) arc[start angle = 180 - \ximax,
      end angle = 180 + \ximax, radius = \driftb mm];

\draw[wall]  (0,0) circle[radius = \strawR mm];
\draw[orbit] (0,0) circle[radius = \driftb mm];
\draw[black!30] (-\strawR, 0) -- (\strawR, 0);
\draw[black!55] (0,0) -- (-57:\strawR)
      node[sym, anchor = north west, text = black] {$\Rstraw$};
\fill (0,0) circle[radius = 0.55mm];

\draw[mirror] (0, -\strawR - 3) -- (0, \strawR + 3)
      node[sym, above] {$\sigma_{i}$};

\draw[track, head]
      ($( \bperp, \deltaz) + ( \tlo*\sxi, -\tlo*\cxi)$)
   -- ($( \bperp, \deltaz) + (-\thi*\sxi,  \thi*\cxi)$);
\draw[mtrack, head]
      ($(-\bperp, \deltaz) + (-\tlo*\sxi, -\tlo*\cxi)$)
   -- ($(-\bperp, \deltaz) + ( \thi*\sxi,  \thi*\cxi)$);

\draw (0,0) -- (\xiangle:\driftb)
      node[pos = 0.55, sym, anchor = south east] {$\impact$};
\draw[black!70] (4.6, 0) arc[start angle = 0, end angle = \xiangle,
      radius = 4.6mm];
\node[sym] at (0.5*\xiangle:6.6) {$\xi$};

\pgfmathsetmacro{\isc}{13}
\coordinate (Q)  at (37, 14);
\coordinate (Q1) at ($(Q) + (\isc*\tuval, 0)$);
\coordinate (Q2) at ($(Q1) + (0, \isc*\tzabs)$);
\draw[black!70] (Q) -- (Q1) -- (Q2);
\draw[black!45] ($(Q1) + (1.4, 0)$) -- ($(Q1) + (1.4, 1.4)$) -- ($(Q1) + (0, 1.4)$);
\draw[hitcol, thick, head] (Q) -- (Q2);
\draw[black!70] ($(Q2) + (0, -3.6)$)
      arc[start angle = 270, end angle = {270 + \xiangle}, radius = 3.6mm];
\node[sym, anchor = east]  at ($(Q1)!0.5!(Q2)$) {$t_{z}$};
\node[sym, anchor = north] at ($(Q)!0.5!(Q1)$) {$|t_{u}|$};
\node[lab, text = hitcol, anchor = south west] at ($(Q)!0.5!(Q2) + (0.5, 0.3)$)
      {$\sqrt{1 - (\uw\cdot\ut)^{2}}$};
\node[sym] at ($(Q2) + ({270 + 0.5*\xiangle}:5.6)$) {$\xi$};

\coordinate (Z0) at (0, {\driftb/\sxi});
\draw[dotted, thick, hitcol] ($(\bperp, \deltaz) + (-\thi*\sxi, \thi*\cxi)$) -- (Z0);
\draw[black!70] ($(Z0) + (0, -3.4)$)
      arc[start angle = 270, end angle = {270 + \xiangle}, radius = 3.4mm];
\node[sym] at ($(Z0) + ({270 + 0.5*\xiangle}:5.3)$) {$\xi$};
\draw[black!55] ($(\bperp, \deltaz) + (180 + \xiangle:1.5)$)
      -- ($(\bperp, \deltaz) + (180 + \xiangle:1.5) + (90 + \xiangle:1.5)$)
      -- ($(\bperp, \deltaz) + (90 + \xiangle:1.5)$);

\draw[dimn] (-\bperp + 2.2, 0) -- (-\bperp + 2.2, \deltaz)
      node[pos = 0.5, sym, anchor = west] {$\Delta z$};

\pgfmathsetmacro{\yshadow}{-\strawR - 8}
\draw[drop] (\bperp, \deltaz)  -- (\bperp, \yshadow);
\draw[drop] (-\bperp, \deltaz) -- (-\bperp, \yshadow);
\draw[allow] (\bgap, \yshadow)  -- (\driftb, \yshadow);
\draw[allow] (-\driftb, \yshadow) -- (-\bgap, \yshadow);
\draw[axis] (-\strawR - 3, \yshadow) -- (\strawR + 3, \yshadow)
      node[sym, right] {$\ud$};
\draw (0, \yshadow - 1.3) -- (0, \yshadow + 1.3);
\node[hit]   at ( \bperp, \yshadow) {};
\node[ghost] at (-\bperp, \yshadow) {};
\node[sym, below = 1.3mm] at ( \bperp, \yshadow) {$+\impact^{\perp}$};
\node[sym, below = 1.3mm] at (-\bperp, \yshadow) {$-\impact^{\perp}$};

\node[hit]   at ( \bperp, \deltaz) {};
\node[ghost] at (-\bperp, \deltaz) {};

\draw[axis] (-27, 13) -- (-20, 13) node[sym, right] {$\ud$};
\draw[axis] (-27, 13) -- (-27, 20) node[sym, above] {$\uz$};
\pic at (-27, 13) {outof};
\node[sym, anchor = east] at (-28.4, 13) {$\uw$};

\end{scope}

\begin{scope}[shift = {(36, -94)}]

\pgfmathsetmacro{\yrow}{6}
\pgfmathsetmacro{\ycen}{-18}
\pgfmathsetmacro{\piside}{0.8}
\pgfmathsetmacro{\xmean}{(2*\piside - 1)*\bperp}

\node[tag] at (-34, 30) {(d)};

\fill[black!3] (-\strawR, -28) rectangle (\strawR, 24);
\draw[wall] (-\strawR, -28) -- (-\strawR, 24);
\draw[wall] ( \strawR, -28) -- ( \strawR, 24);
\draw[wire] (0, -28) -- (0, 24);

\draw (-1.3, \ycen) -- (1.3, \ycen);
\node[sym, anchor = west] at (1.6, \ycen) {$\vec{r}_{\mathrm{wire}}$};
\draw[extn] (-1.3, \ycen) -- (-23.5, \ycen);
\draw[extn] (-\bperp - 1.3, \yrow) -- (-23.5, \yrow);
\draw[dimn] (-22, \ycen) -- node[sym, left] {$\ell$} (-22, \yrow);

\draw[allow] (\bgap, \yrow)  -- (\driftb, \yrow);
\draw[allow] (-\driftb, \yrow) -- (-\bgap, \yrow);
\draw[drop]  (-\bperp, \yrow) -- (\bperp, \yrow);
\foreach \xm in {0, \xmean} {
  \draw[thick] (\xm - 1.1, \yrow - 1.1) -- (\xm + 1.1, \yrow + 1.1)
               (\xm - 1.1, \yrow + 1.1) -- (\xm + 1.1, \yrow - 1.1);
}
\node[hit]   (mup) at ( \bperp, \yrow) {};
\node[ghost] (mum) at (-\bperp, \yrow) {};
\node[sym, below = 1.2mm of mup] {$\vec{\mu}_{+}$};
\node[sym, below = 1.2mm of mum] {$\vec{\mu}_{-}$};
\draw[black!55] (0, \yrow + 1.6) -- (0, \yrow + 9.2);
\node[lab, fill = black!3, anchor = south, text = black] at (0, \yrow + 9.2)
      {$\mathbb{E}[y \mid \vec{x}]$ at $\pi = \tfrac{1}{2}$};
\node[lab, anchor = south, text = black] at (\xmean, \yrow + 1.6)
      {$\pi = \piside$};

\draw[dimn] (-\bperp, \yrow - 8) -- node[sym, below, fill = black!3]
            {$2\impact^{\perp}$} (\bperp, \yrow - 8);

\draw[dimn] (-\strawR, -31) -- node[sym, below] {$2\Rstraw = \SI{5}{\milli\meter}$}
            (\strawR, -31);

\draw[axis] (22, 13) -- (29, 13) node[sym, right] {$\ud$};
\draw[axis] (22, 13) -- (22, 20) node[sym, above] {$\uw$};
\pic at (22, 13) {into};
\node[sym, anchor = north] at (22, 11.4) {$\uz$};

\end{scope}

\end{tikzpicture}
\caption{A quick glance at a straw. The hit and its track are purple, the mirror
hypothesis gold. \textbf{(a)} The readout of equation~\eqref{eq:endtimes}, in the plane
containing the wire and the point of closest approach, not to scale. \textbf{(b)} The
straw in its frame. The track passes through the hit on the dashed circle of radius
$\impact$, and its direction $\ut$ is drawn with its components. \textbf{(c)} The plane
normal to the wire, in which every point of the dashed circle is consistent with the
readout. The track touches that circle at the hit, whose radius leans from $\ud$ by
$\xi$. Perpendicular to that radius, the track leans from $\uz$ by the same $\xi$ where
it meets the mirror line, and the inset draws the dashed triangle of (b) in true shape
with the same lean (equation~\eqref{eq:bperp}). The reflection $\sigma_{i}$ carries the
hit and its track to the mirror at the same $\Delta z$, and the grey arcs, the
directions allowed by $|\cos\xi| \geq |t_{z}|$, project to the two intervals it
exchanges. \textbf{(d)} The transverse target plane on the scale of (c), with the two
hypotheses of equation~\eqref{eq:doublet} and the conditional mean of
equation~\eqref{eq:condmean}, marked ($\times$) at $\pi = 0.8$ and at
$\pi = \tfrac{1}{2}$, where it falls on the wire.}
\label{fig:doublet}
\end{figure}

Each straw is read out at the two ends (CAL and HV, panel (a) of
figure~\ref{fig:doublet}), both reporting a threshold-crossing time and a time over
threshold. Writing $L_{i}$ for the length of wire $i$, $v$ for the signal propagation
speed, $\tau_{i}$ for the time of flight to straw $i$, $t^{\mathrm{drift}}_{i}$ for the
drift time and $\ell_{i}$ for the hit displacement from the wire center,
\begin{equation}
t^{\mathrm{cal}}_{i} = \tzero + \tau_{i} + t^{\mathrm{drift}}_{i}
    + \frac{L_{i}/2 + \ell_{i}}{v},
\qquad
t^{\mathrm{hv}}_{i} = \tzero + \tau_{i} + t^{\mathrm{drift}}_{i}
    + \frac{L_{i}/2 - \ell_{i}}{v}.
\label{eq:endtimes}
\end{equation}
Classical reconstruction maps the end-time difference to $\ell_{i}$ and their mean
minus $\tzero$, $\tau_{i}$ and $L_{i}/2v$ to the drift radius through a calibrated
time-to-distance relation.

\subsection{Simulated sample}
\label{sec:detector:sample}

We use the \MDC simulation campaign, restricted to clean conversion-electron signal
events with one track per event and no background overlay. The sample contains about
$145\,000$ tracks and $4.70 \times 10^{6}$ hits, with a median of $32$ hits per track.
It is split by event into training, validation and test partitions in the ratio
$15 : 3 : 2$; the test partition holds $14\,492$ events and $471\,645$ hits.

The splits are frozen once and reused identically by every run reported here, including
every cell of the ablation of section~\ref{sec:ablation}, so data is never a
confounding variable. Selection is applied at extraction and specified in
section~\ref{sec:representation:selection}.

Two properties of the sample constrain what may be concluded from it. It is
single-track, so the sequence handed to the network contains hits from one particle
only, and multi-particle interleaving is the subject of subsequent work. It is also
monoenergetic by construction, so the truth positions cover only the radii that
conversion-electron helices reach. The companion paper examines the consequences,
including how the performance varies with radial position.

\section{Formulation: representation, hypothesis class, objective}
\label{sec:formulation}

\subsection{Locus of the degeneracy}
\label{sec:formulation:erm}

A supervised reconstruction is an empirical risk minimization over three separable
choices,
\begin{equation}
\hat{f} = \arg\min_{f \in \Hclass}\;
    \mathbb{E}_{(\vec{x},y) \sim p}
    \left[\, \Loss\big(f(\gx(\vec{x})),\, \gy(y)\big) \,\right],
\label{eq:erm}
\end{equation}
where $\gx$ and $\gy$ are the input and target representations fixed by preprocessing,
$\Hclass$ is the hypothesis class realizable by the architecture, and $\Loss$ is the
objective. The three are commonly tuned together, which makes it difficult to attribute
an improvement to any one of them. They are not, however, equally capable of addressing
the problem of section~\ref{sec:intro}.

Let $\sigma_{i} \in \mathbb{Z}_{2}$ denote the reflection of the transverse plane in
the wire of straw $i$. Two facts about this action, both immediate, drive what follows.

\begin{proposition}[The drift degeneracy is irreducible by any representation]
\label{prop:degeneracy}
The single-straw observation is $\mathbb{Z}_{2}$-invariant,
$\vec{x}_{i} \circ \sigma_{i} = \vec{x}_{i}$, because the drift radius is unsigned, up
to a sub-millimeter Lorentz shift along the wire. The target is
$\mathbb{Z}_{2}$-equivariant, $\sigma_{i}(y_{i}) \neq y_{i}$ away from the wire. Hence,
for a flux symmetric about the wire, the conditional law is symmetric,
\begin{equation}
p(\sigma_{i} y \mid \vec{x}_{i}) = p(y \mid \vec{x}_{i}),
\label{eq:z2sym}
\end{equation}
and equation~\eqref{eq:z2sym} survives every invertible representation, since
$p(y \mid \gx(\vec{x})) = p(y \mid \vec{x})$. It also survives every invertible target
map $\gy$, which only conjugates $\sigma_{i}$ into $\gy\sigma_{i}\gy^{-1}$
(supplement~\cite{SupplementI}, section 1.2). As a property of the joint law, it binds
every hypothesis class and loss conditioned on straw $i$ alone and yields only to the
other hits of the event. Once those hits enter, $\Hclass$ decides whether their
information is reachable and $\Loss$ whether the asymmetry is expressed or averaged
away.
\end{proposition}

Equation~\eqref{eq:z2sym} rests on two assumptions beyond the invariance of the
readout. The prior over track positions must be symmetric about the wire,
$p(y) = p(\sigma_{i} y)$, and so must the law of the hit's offset from the plane of its
straw; both hold for any flux that does not vary on a $\SI{5}{\milli\meter}$ scale.
Section 1.2 of the supplement~\cite{SupplementI} states them as axioms and proves the
proposition from them, including the case of a non-invertible $\gx$, where a coarsening
destroys information without manufacturing the distinction the symmetry removes.

The single-straw invariance is larger than $\mathbb{Z}_{2}$ before the target space is
taken into account, and the reduction is geometric. The isometries preserving both the
drift radius and the along-wire coordinate fix the wire axis pointwise, which is $O(2)$
in the plane normal to the wire, so one straw's readout is consistent with a full
circle of radius $\impact$ threaded on that wire. Only its reflection $\sigma_{i}$
descends to the transverse target, so $\mathbb{Z}_{2}$ is the whole symmetry of the
conditional law (supplement~\cite{SupplementI}, section 1.1). The circle projects onto
a segment of half-length $\impact$ across the wire, and the hit's depth offset
$\Delta z_{i}$, which the identifier leaves unresolved, fixes the distance from the
wire but not the side. Given $\Delta z_{i}$, the two surviving hypotheses for hit $i$,
drawn in panels (c) and (d) of figure~\ref{fig:doublet}, are
\begin{equation}
\vec{r}_{\mathrm{wire},i} + \ell_{i}\uw_{i} \pm \impact_{i}^{\perp}\,\ud_{i},
\qquad
\impact_{i}^{\perp} = \sqrt{\impact_{i}^{2} - \Delta z_{i}^{2}} ,
\label{eq:doublet}
\end{equation}
with $\impact_{i}^{\perp}$ the in-plane offset, $\vec{r}_{\mathrm{wire},i}$ the
transverse wire center, $\uw_{i}$ the wire direction and
$\ud_{i} = \uz \times \uw_{i}$, separated by $2\impact_{i}^{\perp}$, not
$2\impact_{i}$, since closest approach need not occur in the wire's transverse plane.
With $\ut_{i}$ the track tangent at hit $i$ and $t_{z}$ its longitudinal component,
which the axial field holds fixed along the helix, both drawn in panel (b) of
figure~\ref{fig:doublet},
\begin{equation}
\cos\xi_{i} = \frac{t_{z}}{\sqrt{1 - (\uw_{i}\cdot\ut_{i})^{2}}},
\qquad
\impact_{i}^{\perp} = \impact_{i}|\cos\xi_{i}|,
\qquad
\Delta z_{i} = \impact_{i}\sin\xi_{i} ,
\label{eq:bperp}
\end{equation}
so the two coincide only for a trajectory parallel to the wire in projection. As
$|\cos\xi_{i}| \geq |t_{z}|$, the pitch of the track confines the signed offset $s$ of
the hit along $\ud_{i}$ to two intervals,
$|t_{z}|\impact_{i} \leq |s| \leq \impact_{i}$, one on each side of the wire, which
$\sigma_{i}$ exchanges.

A conventional track fit performs the same reduction by other means. Given a trajectory
hypothesis the direction of closest approach $\uw \times \ut$ is determined, so the
ambiguity enters a Kalman fit as a per-hit sign rather than a continuous nuisance
parameter. There the track state supplies that direction. Here only the other hits of
the event can supply it. What is specific to this work is therefore not the two-fold
ambiguity, which is common to all straw tracking, but its irreducibility by $\gx$.
Section~\ref{sec:discussion} returns to the joint consistency of the hits, which a
per-hit objective cannot reward.

Preprocessing still shapes $p(y)$, and a nonlinear $\gy$ degrades the uncertainties
(section~\ref{sec:ablation}), yet it gives no leverage on the degeneracy.

\subsection{Why a predictive density and not a point estimate}
\label{sec:formulation:density}

The population minimizer of squared error is the conditional mean. Under an unresolved
two-fold ambiguity with lobes at
$\vec{\mu}_{\pm} = \vec{r}_{\mathrm{wire}} + \ell\uw \pm \impact^{\perp}\ud$ carrying
weights $\pi$ and $1 - \pi$,
\begin{equation}
\mathbb{E}[y \mid \vec{x}]
 = \pi \vec{\mu}_{+} + (1-\pi)\vec{\mu}_{-}
 = \vec{r}_{\mathrm{wire}} + \ell\uw + (2\pi - 1)\,\impact^{\perp}\ud,
\label{eq:condmean}
\end{equation}
which at $\pi = \tfrac{1}{2}$ is the point on the wire (figure~\ref{fig:doublet}), a
point not occupied by the particle, with probability one. A perfectly converged
squared-error model therefore returns a systematically wrong point. This is a property
of the objective, invariant to $\Hclass$ and to $\gx$, and a consequence of
proposition~\ref{prop:degeneracy}.

The population minimizer of absolute error is the conditional median, and on the same
doublet the two functionals part company. For any $\pi \neq \tfrac{1}{2}$ the mean of
equation~\eqref{eq:condmean} lies strictly between the lobes, at a point no trajectory
occupied, while the median lies inside the dominant lobe, committing to a side where
the mean splits the difference.

Huber~\cite{Huber:1964} interpolates between the two. Its population minimizer solves
$\mathbb{E}[\max(-\delta,\min(y-\theta,\delta))] = 0$, running from the mean at
$\delta\to\infty$ to the median at $\delta\to 0$, monotonically on the two lobes of
equation~\eqref{eq:condmean}, and so inherits some of the median's commitment to a
lobe. That is likely why Huber beats squared error under the affine scalings but not
under the power scaling (section~\ref{sec:ablation}), where a fixed $\delta$ lacks
fixed physical meaning.

A mixture density network (MDN)~\cite{Bishop:1994} avoids this failure by predicting a
distribution. The head emits per hit the parameters of a $\Kcomp$-component Gaussian
mixture,
\begin{equation}
p(y \mid \vec{x}) = \sum_{k=1}^{\Kcomp} \pi_{k}\,
    \mathcal{N}(y;\, \vec{\mu}_{k}, \Sigma_{k}),
\qquad \Sigma_{k} = L_{k}L_{k}^{\top},
\label{eq:mdn}
\end{equation}
with $\pi$ from a softmax, $L_{k,dd} = \mathrm{softplus}(a_{k,dd}) + \sfloor$ on the
raw outputs $a$ and free off-diagonals, trained via negative log likelihood (NLL), a
strictly proper scoring rule~\cite{Gneiting:2007}. Both lobes of
equation~\eqref{eq:condmean} can then be represented simultaneously, expressing rather
than averaging the ambiguity. Section~\ref{sec:bought:density} measures what the
trained head actually does.

\subsection{Anisotropy, and why residuals are quoted in a polar frame}
\label{sec:formulation:anisotropy}

The two transverse directions of a straw measurement are not equivalent. The direction
across the wire is measured by drift time; the direction along it is measured by time
division, and there is no reason for the two to deliver the same resolution. A
Cartesian residual is therefore not a physical quantity but an orientation-weighted
blend, for uncorrelated polar components,
\begin{equation}
\sigma^{2}_{x}(\text{hit}) = \sigma^{2}_{\rho}\cos^{2}\varphi
                           + \sigma^{2}_{\varphi}\sin^{2}\varphi,
\label{eq:blend}
\end{equation}
with a mixing angle set by where in the tracker the hit lies. Cartesian resolution is a
statement about where one looks. Over twelve seeds the delivered model gives
$\scorephi/\scorerho = 2.34 \pm 0.26$ (table~\ref{tab:standing}), so the mixing angle
is no small correction.

Every headline number in this paper is therefore quoted in the polar frame, which
section~\ref{sec:methods:polar} defines. The exception is the ablation of
section~\ref{sec:ablation}, which predates the frame analysis and is retained in
Cartesian coordinates, since its conclusions concern relative ordering across
identically measured cells, which equation~\eqref{eq:blend} preserves when the cells
are ordered alike in both polar components.

\section{From readout to input tensor}
\label{sec:representation}

This section specifies $\gx$ and $\gy$ of equation~\eqref{eq:erm}. Symmetry determines
the timing quotient, derived in section~\ref{sec:timing}, and the target scaling, which
the frame group fixes up to a constant.

\subsection{Extraction and selection}
\label{sec:representation:selection}

Each track must carry a successful \KinKal~\cite{Mu2e:KinKal} fit with positive status
under the electron hypothesis, and each of its hits must be active in that fit with a
side assigned. Hits must lie in the tracker annulus,
$380 \leq \rho \leq \SI{700}{\milli\meter}$, with true drift radius below the straw
radius, and events need at least five hits.

Exact duplicate rows make up less than $0.05\%$ of hits, far below the seed scatter of
any quoted number (supplement~\cite{SupplementI}, section 4.1).

\subsection{Combinatorial identifiers}
\label{sec:representation:uid}

The only structural input is a pair of integers per hit. The plane index is retained as
given. The transverse identifier is the closed-form
\begin{equation}
\uid = (\mathrm{plane}\cdot 6 + \mathrm{panel})\cdot 96 + \mathrm{straw}
\;\in\; [0,\,20735],
\label{eq:uid}
\end{equation}
a mixed-radix encoding stable across the file and staged training subsets. The layer
index is dropped since $\mathrm{layer} = \mathrm{straw} \bmod 2$ identically. Three
assertions are checked at construction and hold over the whole sample, namely that
equation~\eqref{eq:uid} stays within the geometric range, the layer identity holds so
the radix discards no degree of freedom, and
$(\mathrm{plane},\mathrm{panel},\mathrm{straw}) \mapsto \uid$ is injective.

Nothing in equation~\eqref{eq:uid} is metric. It labels readout channels in the way a
data-acquisition system already does, carrying no precise coordinates or spatial
measurements.

\subsection{Grouping and ordering}
\label{sec:representation:order}

Hits are grouped by event and sorted by plane index and, within a plane, by one of
their two raw end times (equation~\eqref{eq:endtimes}). Sorting by truth $z$ is
excluded twice over, since it does not exist at inference and since within a fixed
$(\mathrm{plane},\mathrm{panel},\mathrm{layer})$ it varies by up to $\Rstraw$ with
where the particle passed, which would leak the target
(section~\ref{sec:detector:geometry}). The consequence is a symmetry the architecture
violates, stated where the representation is defined to expose the cost.

\begin{proposition}[Plane sorting leaves a Young-subgroup symmetry]
\label{prop:young}
An event is a set of hits, and sorting it by plane fixes the order between planes but
not within them. With $n_{k}$ hits in plane $k$, the reconstruction target is therefore
equivariant under the Young subgroup
\begin{equation}
S_{\vec{n}} \;=\; \prod_{k} S_{n_{k}} \;\subset\; S_{N},
\qquad \textstyle\sum_{k} n_{k} = N,
\end{equation}
of permutations preserving plane order and permuting the hits within each plane
arbitrarily. Any reconstruction of the hit positions should be equivariant under
$S_{\vec{n}}$ (supplement~\cite{SupplementI}, section 2.1).
\end{proposition}

Self-attention is $S_{N}$-equivariant and hence equivariant under every subgroup
including $S_{\vec{n}}$, while a positional encoding and a recurrence are not, since
they read a total order. The within-plane sort by a raw end time makes that order a
function of the input and the delivered reconstruction equivariant up to ties in that
time. The time order need not follow the traversal, however.
Section~\ref{sec:model:sequence} argues why the resulting model is nonetheless right
for this sample, and when it stops being so.

\subsection{Padding and the mask hierarchy}
\label{sec:representation:mask}

Events are padded to a common length with distinct out-of-range sentinels. The validity
mask is \emph{derived} from these, marking a slot valid only when neither its
continuous nor its integer row is wholly sentinel. It is enforced at six points of the
forward pass, of which figure~\ref{fig:architecture} draws four, and once more in the
loss and metrics (supplement~\cite{SupplementI}, section 3.4). The repetition is needed
because padded slots do not stay zero on their own. Since layer
normalization~\cite{Ba:2016} returns $0 \cdot \gamma + \beta = \beta$ for an all-zero
input, a slot that packing has zeroed regains the learned bias $\beta$ at the
normalization after the recurrent layer and carries it onward. Key-padding masks stop
such a slot from being attended \emph{to}, yet they do not stop it from producing an
output as a query, and re-zeroing and the loss mask therefore keep $\beta$ out of both
the objective and the output. With the longest event at $163$ hits against a median of
$32$, most slots in any batch are padding, and an error here would be paid on most of
the tensor.

\subsection{Target scaling is fixed by the frame group}
\label{sec:representation:scaling}

Continuous features are standardized per channel on the training partition only,
applied to valid slots with the sentinel reimposed. The targets require more care,
because they are the components of a vector in the transverse plane, and the object the
model must deliver is a covariance in that plane.

\begin{proposition}[Only conformal target maps commute with the frame]
\label{prop:schur}
Let $G = SO(2)$ act on the transverse plane in its real two-dimensional representation,
which is irreducible over $\mathbb{R}$. By Schur's lemma~\cite{FultonHarris:1991} the
commutant of that representation is
\begin{equation}
\mathrm{End}_{G}(\mathbb{R}^{2}) = \{\,aI + bJ \;:\; a,b \in \mathbb{R}\,\},
\qquad J = \begin{pmatrix} 0 & -1 \\ 1 & 0\end{pmatrix},
\end{equation}
the algebra of scaled rotations. An invertible linear target map therefore commutes
with every frame rotation if and only if it is an orientation-preserving conformal map.
In particular a diagonal map $\mathrm{diag}(s_{x}, s_{y})$ commutes only when
$s_{x} = s_{y}$ (supplement~\cite{SupplementI}, section 2.2).
\end{proposition}

Per-axis scaling with $s_{x} \neq s_{y}$ is therefore an anisotropic stretch. The
likelihood is invariant up to a constant under any invertible affine map, so the
covariance survives a stretch, but frame equivariance does not, since the panel
orientations, rotations of one another in the laboratory, stop being so in scaled
coordinates. We fit a \emph{single} scaler on one coordinate and apply it to both,
making $\gy$ a similarity transform $y \mapsto (y-\mu)/s$.

\section{Architecture}
\label{sec:model}

\begin{figure}[tbp]
\centering
\begin{tikzpicture}[
  font = \small,
  node distance = 4mm,
  io/.style      = {draw, rounded corners = 1pt, align = center, inner sep = 3pt,
                    minimum height = 9mm, text width = 40mm, fill = black!4},
  op/.style      = {draw, align = center, inner sep = 3pt,
                    minimum height = 7mm, text width = 56mm},
  core/.style    = {draw, very thick, align = center, inner sep = 3pt,
                    minimum height = 8mm, text width = 56mm, fill = black!7},
  mdnout/.style  = {draw, rounded corners = 1pt, align = center, inner sep = 3pt,
                    minimum height = 9mm, text width = 56mm, fill = black!4},
  sub/.style     = {draw, align = center, inner sep = 2pt, font = \footnotesize,
                    minimum height = 6mm, text width = 32mm, fill = white},
  maskbar/.style = {draw, dashed, fill = black!3, inner sep = 0pt,
                    minimum width = 8mm},
  flow/.style = {-{Latex[length = 2mm, width = 1.6mm]}, thick},
  ctrl/.style = {-{Latex[length = 1.6mm, width = 1.3mm]}, dashed, black!55},
  dim/.style  = {font = \scriptsize, black!55, anchor = west, xshift = 2mm},
  lab/.style  = {font = \scriptsize, black!55, above, inner sep = 1pt}
]

\node[io] (disc) at (-25mm, 0) {Combinatorial indices\\[-2pt]
                  {\footnotesize plane, \texttt{straw\_uid}}};
\node[io] (cont) at ( 25mm, 0) {Digital readout\\[-2pt]
                  {\footnotesize $\ttil$,\, $\dt$,\, $\ToT^{\mathrm{cal}}$,\,
                    $\ToT^{\mathrm{hv}}$}};

\node[io, below = 7mm of disc, text width = 48mm] (embed)
                  {Embedding tables\\[-2pt]
                  {\footnotesize plane $\to 37$,\ \ \texttt{straw\_uid} $\to 32$}};

\node[op, below = 7mm of embed.south, anchor = north, xshift = 25mm]
                             (concat) {concatenate,\ \ $37 + 32 + 4$};
\node[op,   below = of concat] (proj)  {linear $73 \to 512$,\ \ SiLU};
\node[op,   below = of proj]   (pe)    {$+$ sinusoidal positional encoding};
\node[core, below = of pe]     (lstm)  {BiLSTM, hidden $256$, bidirectional\\[-2pt]
                                        {\footnotesize dropout $0.2$, LayerNorm}};
\node[op,   below = of lstm]   (up)    {linear $512 \to 512$,\ \ SiLU};
\node[core, below = of up]     (tr)    {$5\times$ transformer block};
\node[op,   below = of tr]     (head)  {head FFN $512 \to 512 \to 256 \to 128$\\[-2pt]
                                        {\footnotesize SiLU, dropout $0.15$ / $0.10$}};
\node[op,   below = of head]   (lin)   {linear $128 \to \Kcomp(1 + \Dtar + 3) = 60$};
\node[mdnout, below = of lin]  (mdn)   {mixture parameters per hit\\[-2pt]
                                        {\footnotesize $\pi_{k}$,\ \ $\vec{\mu}_{k}$,%
                                         \ \ $L_{k}$\ \ for $k = 1 \ldots \Kcomp$}};

\draw[flow] (disc)         -- (embed);
\draw[flow] (embed.south)  -- (embed.south |- concat.north);
\draw[flow] (cont.south)   -- (cont.south  |- concat.north);
\draw[flow] (concat) -- (proj);
\draw[flow] (proj)   -- (pe);
\draw[flow] (pe)     -- (lstm);
\draw[flow] (lstm)   -- (up);
\draw[flow] (up)     -- (tr);
\draw[flow] (tr)     -- (head);
\draw[flow] (head)   -- (lin);
\draw[flow] (lin)    -- (mdn);

\node[dim] at (concat.east) {$[B,\, S,\, 73]$};
\node[dim] at (proj.east)   {$[B,\, S,\, 512]$};
\node[dim] at (lstm.east)   {$[B,\, S,\, 512]$};
\node[dim] at (mdn.east)    {$[B,\, S,\, \Kcomp,\, 6]$};

\coordinate (mx)   at ($(concat.west) + (-22mm, 0)$);
\coordinate (mtop) at (mx |- concat.north);
\coordinate (mbot) at (mx |- lin.south);
\node[maskbar, fit = (mtop) (mbot)] (bar) {};
\node[rotate = 90, font = \footnotesize, align = center] at (bar.center)
     {padding mask};

\draw[ctrl] (bar.east |- concat) -- node[lab] {zero pad} (concat.west);
\draw[ctrl] (bar.east |- lstm)   -- node[lab] {lengths}  (lstm.west);
\draw[ctrl] (bar.east |- tr)     -- node[lab] {key pad}  (tr.west);
\draw[ctrl] (bar.east |- lin)    -- node[lab] {zero pad} (lin.west);

\node[sub, right = 30mm of tr, yshift = 24mm] (mha)
      {multi-head attention\\ $8$ heads, $d_{k} = 64$};
\node[sub, below = 3mm of mha] (an1) {add \& LayerNorm};
\node[sub, below = 3mm of an1] (ffn)
{FFN $512 \to 1024 \to 512$\\ SiLU, dropout $0.15$};
\node[sub, below = 3mm of ffn] (an2) {add \& LayerNorm};

\draw[flow] (mha) -- (an1);
\draw[flow] (an1) -- (ffn);
\draw[flow] (ffn) -- (an2);

\begin{scope}[on background layer]
  \node[draw, dotted, thick, rounded corners = 2pt, fit = (mha) (an2),
        inner sep = 3mm, fill = black!3] (inset) {};
\end{scope}
\node[above = 0.3mm of inset, font = \footnotesize] {one block};
\draw[dotted, thick, black!60] (tr.north east) -- (inset.north west);
\draw[dotted, thick, black!60] (tr.south east) -- (inset.south west);

\end{tikzpicture}
\caption{Network architecture. Embedding tables encode the combinatorial indices, which
join the digital readouts before a recurrent stage, five transformer blocks and a
per-hit mixture-density head. Dashed lines carry the padding mask, derived once from
the sentinel values and applied four times.}
\label{fig:architecture}
\end{figure}
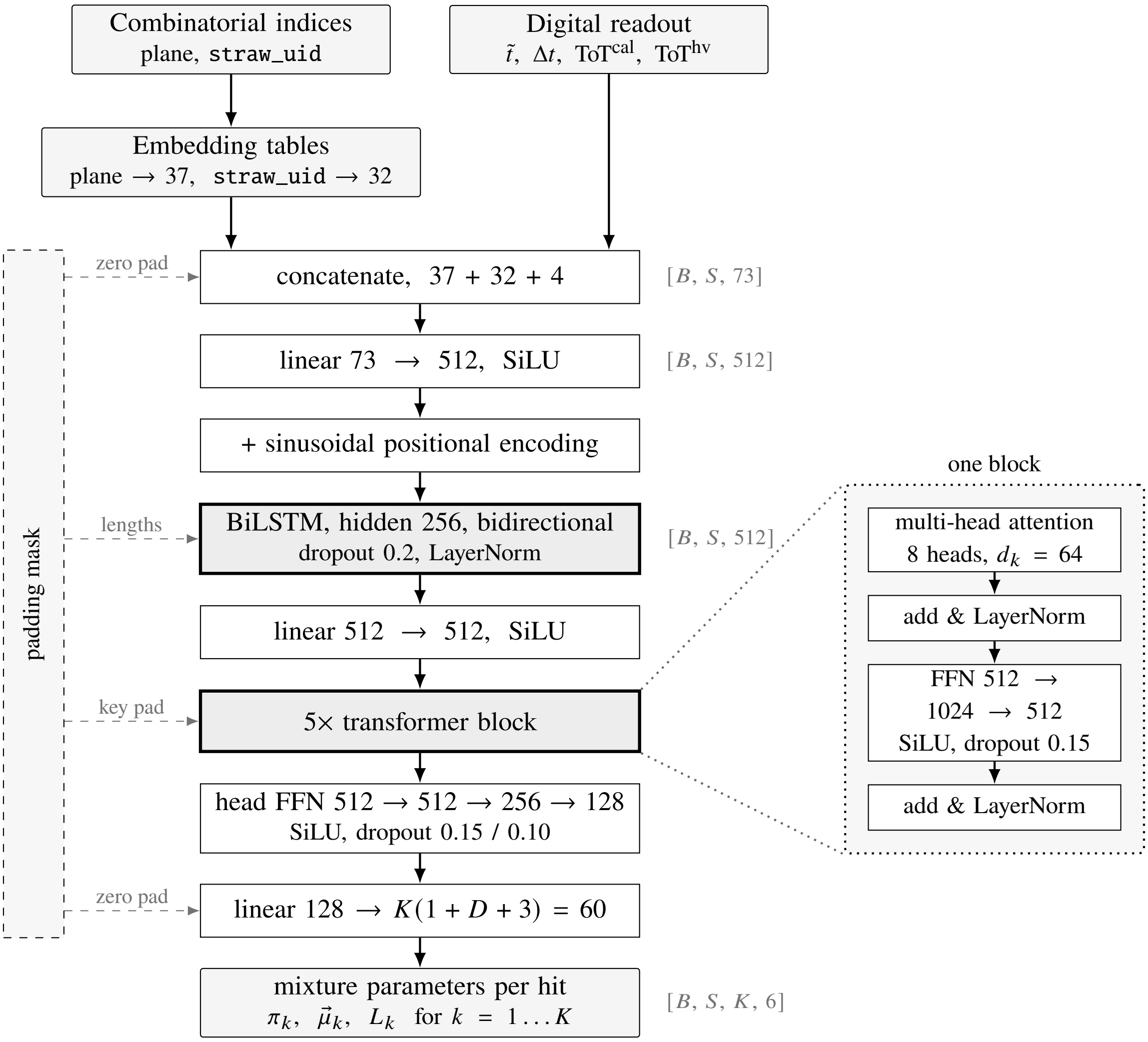

This section specifies the hypothesis class $\Hclass$, which
figure~\ref{fig:architecture} summarizes, and what each of its components is for. Every
measurement in this paper uses this hypothesis class, except those of
sections~\ref{sec:bought:topology} and~\ref{sec:ablation}. Three of the four choices,
the embeddings, attention and the head, follow from properties of the input established
in sections~\ref{sec:detector} and~\ref{sec:representation}; the fourth, the recurrent
layer, is an assumption about the sample, stated as such.

\subsection{The identifier embeddings}
\label{sec:model:topology}

The two integers of section~\ref{sec:representation:uid} must become vectors. The
obvious approach, one table per index, gives the straw index no main effect.

\begin{proposition}[The $C_{3}$ projector annihilates the straw main effect]
\label{prop:sixfold}
The three panels on each face of a plane are rotations of one another through
$120^{\circ}$, so the transverse wire position is the image of a straw offset under a
panel rotation, $\vec{r}_{\mathrm{wire}} = h_{f}\,g_{p}\, \vec{s}(\mathrm{straw})$,
where $g_{p} \in C_{3} \subset SO(2)$ turns panel $0$ of the face into panel $p$,
$h_{f} \in SO(2)$ is the orientation of face $f$, and both act on the transverse plane
as rotation matrices. The analysis-of-variance main effect $\vec{d}_{s}$ of the straw
index is its average over panels. For panel weights $w_{f}$ that depend only on the
face, the averaging operator factors through that of $C_{3}$,
\begin{equation}
\frac{\sum_{f} w_{f} \sum_{g \in C_{3}} h_{f}\,g}{|C_{3}|\sum_{f} w_{f}}
 = \bigg(\frac{\sum_{f} w_{f}\,h_{f}}{\sum_{f} w_{f}}\bigg)\,P,
\qquad
P = \frac{1}{|C_{3}|}\sum_{g \in C_{3}} g,
\end{equation}
with $P$ the projector onto the trivial isotypic component of $\mathbb{R}^{2}$ under
$C_{3}$. The plane contains no trivial summand under $C_{3}$, so $P = 0$ and
$\vec{d}_{s} = \vec{0}$ for every straw. A factorized identifier, one table per index,
therefore gives its straw table exactly zero main effect on the transverse wire
position, and the straw's directional content sits in its interaction with the panel
(supplement~\cite{SupplementI}, section 2.3).
\end{proposition}

The proposition holds for every cyclic group $C_{n}$ with $n \geq 2$, since a rotation
by $2\pi/n$ cannot fix a nonzero vector. At $n = 3$, $\vec{d}_{s}$ vanishes per face at
any occupancy, figure~\ref{fig:plane}(a). A joint identifier table encodes the
interaction directly, whereas factorized tables leave it to the network.

The remedy is a single lookup on $\uid$, dimensioned asymmetrically on purpose. The
plane index gets $37$ dimensions for $36$ planes, essentially an identity encoding,
since the plane effect is a $36$-valued function of $z$ shared by $576$ straws each and
is estimated from every hit. The transverse identifier gets $32$ dimensions for
$20\,736$ straws. The $3.52\times10^{6}$ training hits leave roughly $170$ per straw
and five per table parameter, and since rows share no parameters, a rarely hit straw's
row is barely trained. That shows in the tail, where $0.709\%$ of hits lie in straws
seen twenty times or fewer and carry $(2.7 \pm 2.3)\%$ of the summed squared residual
over the twelve trainings. Section~\ref{sec:bought:topology} measures the four
parameterizations against one another and tests the proposition directly.

\subsection{Sequence and setting}
\label{sec:model:sequence}

Embedded identifiers and continuous features are concatenated, projected and given a
sinusoidal positional encoding. A bidirectional long short-term memory (LSTM)
layer~\cite{Hochreiter:1997, Graves:2005} precedes five transformer
blocks~\cite{Vaswani:2017}, sized as in figure~\ref{fig:architecture}, a division of
labor with two physical interpretations.

Self-attention is permutation-equivariant, and sinusoidal encoding injects rank token
by token, so no explicit distance between hits enters the attention weights
(supplement~\cite{SupplementI}, section 3.3). The recurrence supplies locality in rank
because a trajectory sampled at the tracker planes is a discrete-time Markov process in
which multiple scattering acts as process noise. Run bidirectionally, it mirrors a
Kalman smoother instead of a filter~\cite{Fruhwirth:1987}. This remains a design
rationale instead of a measurement. The core assumption that rank adjacency implies
physical proximity holds for a plane-sorted single-track sample, except where a curling
track re-enters the tracker, and fails when a second particle interleaves, making it
the first component to replace for multi-particle input.

Attention supplies the complementary mechanism. Hit ambiguity is resolved by
determining whether a hypothesis aligns with the trajectory defined by the other hits.
This calls for an all-to-all query that is not local in rank. Whereas recurrence
propagates this information through $N-1$ sequential nonlinear maps, attention connects
any two hits at a path length of one. The mechanism is bidirectional with no causal
mask because a trajectory lacks a preferred inference direction. The feed-forward
network in each block provides the stack's only learned per-token nonlinearity, which
with the residual connections keeps the stack from the low-rank collapse of pure
attention~\cite{Dong:2021}.

\subsection{The head is per-hit by construction}
\label{sec:model:head}

The final feed-forward head narrows before a linear expansion to the
$\Kcomp\,[1 + \Dtar + \Dtar(\Dtar+1)/2] = 60$ mixture parameters of
equation~\eqref{eq:mdn}. It is strictly pointwise and performs no operation across
hits. All aggregation is complete before the head is reached, so it delivers one
marginal density per hit, the form a downstream fit consumes as a measurement, weighted
through $\Sigma_{i}$ as in equation~\eqref{eq:weight}. The fit treats those
measurements as independent, and whatever correlation the shared backbone leaves
between hits passes through it. The $60$ outputs are heterogeneous in role and scale,
and a bottleneck before the expansion forces a compressed per-hit summary.

\subsection{Optimization}
\label{sec:model:optim}

Optimization uses Adam~\cite{Kingma:2015}, and the variance floor $\sfloor$ of
equation~\eqref{eq:mdn} is annealed geometrically. Because the floor changes the
objective while it anneals, validation losses are comparable across epochs only once it
has landed, so checkpoints are selected only after that. Appendix~\ref{app:config}
tabulates the full configuration. The implementation uses \PyTorch.

\section{Evaluation methodology}
\label{sec:methods}

All quantities defined below are computed post-training from simulation truth records.
The polar frame, data-derived wire map, and circle fits are evaluation constructs
excluded from the training graph. Defined as each straw's mean truth position, the wire
map enters inference only through the straw projection of
section~\ref{sec:results:failures}. Because these constructs depend only on the sample
of section~\ref{sec:detector}, they evaluate every model identically and govern all
comparisons from section~\ref{sec:bought} onward, including the Cartesian component of
the ablation in section~\ref{sec:ablation}.

\subsection{The local polar frame}
\label{sec:methods:polar}

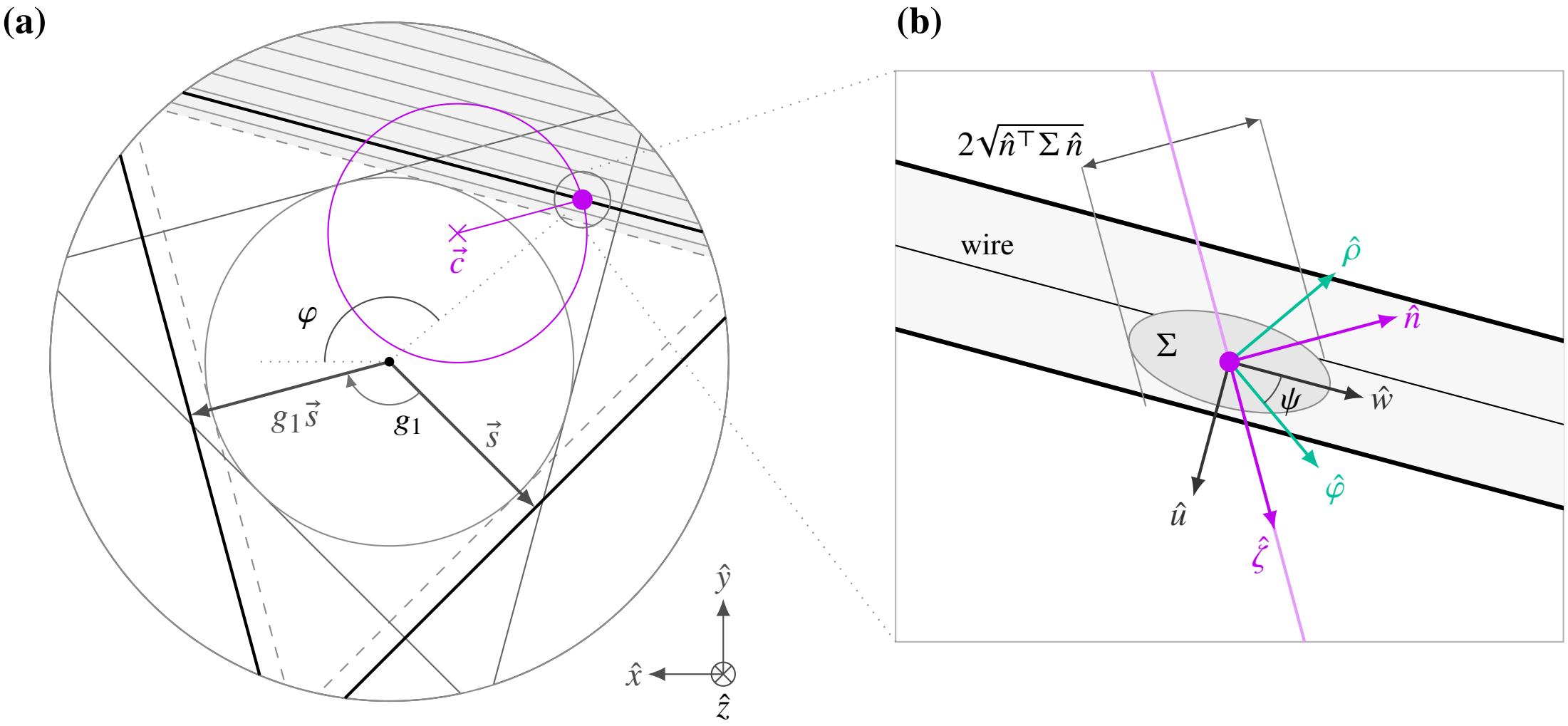
\begin{figure}[tbp]
\centering
\definecolor{paperpurple}{HTML}{BF04EF}
\definecolor{paperteal}{HTML}{04EFBF}
\colorlet{hitcol}{paperpurple}
\colorlet{polcol}{paperteal!80!black}
\begin{tikzpicture}[
  x = 1mm, y = 1mm,
  font = \small,
  wall/.style   = {very thick},
  wire/.style   = {thin},
  ring/.style   = {thin, black!45},
  nearface/.style = {draw = black!60, thin},
  farface/.style  = {draw = black!45, thin, dashed},
  straw/.style  = {thin, black!40},
  pick/.style   = {thick, black},
  track/.style  = {thick, hitcol},
  extn/.style   = {dotted, black!45},
  hit/.style    = {circle, fill = hitcol, inner sep = 0pt, minimum size = 1.9mm},
  vec/.style  = {-{Latex[length = 1.8mm, width = 1.4mm]}, thick},
  axis/.style = {-{Latex[length = 1.6mm, width = 1.3mm]}, black!70},
  dimn/.style = {{Latex[length = 1.3mm, width = 1.1mm]}-{Latex[length = 1.3mm,
                 width = 1.1mm]}, black!55},
  lab/.style  = {font = \scriptsize, black!55, inner sep = 1pt},
  sym/.style  = {font = \footnotesize, inner sep = 1pt},
  tag/.style  = {font = \small\bfseries, anchor = north west, inner sep = 0pt},
  pics/into/.style  = {code = {
      \draw[black!70] (0,0) circle[radius = 1.1mm];
      \draw[black!70] (-0.75,-0.75) -- (0.75,0.75) (-0.75,0.75) -- (0.75,-0.75);}}
]

\pgfmathsetmacro{\sc}{0.045}
\pgfmathsetmacro{\rin}{380*\sc}
\pgfmathsetmacro{\rout}{700*\sc}
\pgfmathsetmacro{\half}{acos(380/700)}
\pgfmathsetmacro{\hitpanel}{75}
\pgfmathsetmacro{\psiang}{35}
\pgfmathsetmacro{\hitang}{\hitpanel - \psiang}
\pgfmathsetmacro{\hitrho}{520}
\pgfmathsetmacro{\strawd}{\hitrho*cos(\psiang)}
\pgfmathsetmacro{\Rtrk}{267}
\pgfmathsetmacro{\Rpage}{\Rtrk*\sc}
\pgfmathsetmacro{\nang}{15}
\pgfmathsetmacro{\wang}{\hitpanel - 90}

\begin{scope}[shift = {(-38, 0)}]

\node[tag] at (-36, 33) {(a)};

\fill[black!5] ({\hitpanel - \half}:\rout) arc[start angle = {\hitpanel - \half},
      end angle = {\hitpanel + \half}, radius = \rout mm] -- cycle;

\foreach \th in {75, 195, 315} {
  \draw[farface] ({\th - \half}:\rout) arc[start angle = {\th - \half},
        end angle = {\th + \half}, radius = \rout mm] -- cycle;
}
\foreach \th in {105, 225, 345} {
  \draw[nearface] ({\th - \half}:\rout) arc[start angle = {\th - \half},
        end angle = {\th + \half}, radius = \rout mm] -- cycle;
}
\draw[ring] (0,0) circle[radius = \rin mm];
\draw[ring] (0,0) circle[radius = \rout mm];

\pgfmathsetmacro{\hwpick}{700*sqrt(1 - (\strawd/700)^2)*\sc}
\begin{scope}[rotate = \wang]
  \foreach \rr in {400, 440, ..., 680} {
    \pgfmathsetmacro{\hw}{700*sqrt(1 - (\rr/700)^2)*\sc}
    \draw[straw] (-\hw, \rr*\sc) -- (\hw, \rr*\sc);
  }
  \draw[pick] (-\hwpick, \strawd*\sc) -- (\hwpick, \strawd*\sc);
\end{scope}

\begin{scope}[rotate = 225]
  \draw[pick] (-\hwpick, \strawd*\sc) -- (\hwpick, \strawd*\sc);
\end{scope}
\begin{scope}[rotate = 105]
  \draw[pick] (-\hwpick, \strawd*\sc) -- (\hwpick, \strawd*\sc);
\end{scope}
\draw[vec, black!70] (0,0) -- (315:\strawd*\sc)
      node[sym, pos = 0.62, anchor = south west] {$\vec{s}$};
\draw[vec, black!70] (0,0) -- (195:\strawd*\sc)
      node[sym, pos = 0.62, anchor = north west] {$g_{1}\vec{s}$};
\draw[-{Latex[length = 1.3mm, width = 1.1mm]}, black!55]
      (315:4) arc[start angle = 315, end angle = 195, radius = 4mm];
\node[lab, text = black] at (287:6.2) {$g_{1}$};

\coordinate (H) at (\hitang:\hitrho*\sc);
\coordinate (C) at ($(H) + (\nang + 180:\Rtrk*\sc)$);
\draw[track, thin] (C) circle[radius = \Rpage mm];
\draw[hitcol] (C) -- (H);
\draw[hitcol] ($(C) + (-0.8,-0.8)$) -- ($(C) + (0.8,0.8)$)
              ($(C) + (-0.8,0.8)$) -- ($(C) + (0.8,-0.8)$);
\node[sym, text = hitcol, anchor = north] at ($(C) + (0, -0.9)$) {$\vec{c}$};

\draw[extn] (0,0) -- (180:12);
\draw[extn] (0,0) -- (H);
\draw[black!70] (180:6) arc[start angle = 180, end angle = \hitang, radius = 6mm];
\node[sym] at (152:8.6) {$\varphi$};
\node[hit] at (H) {};
\draw[black!55] (H) circle[radius = 2.6mm];
\fill (0,0) circle[radius = 0.45mm];

\draw[axis] (31, -29) -- (24, -29) node[sym, left] {$\hat{x}$};
\draw[axis] (31, -29) -- (31, -22) node[sym, above] {$\hat{y}$};
\pic at (31, -29) {into};
\node[sym, anchor = north] at (31, -30.4) {$\uz$};

\end{scope}

\pgfmathsetmacro{\kz}{3}
\pgfmathsetmacro{\bperp}{0.8*\kz}
\pgfmathsetmacro{\sw}{3.2*\kz}
\pgfmathsetmacro{\su}{1.4*\kz}
\pgfmathsetmacro{\nw}{cos(\nang - \wang)}
\pgfmathsetmacro{\nr}{sin(\nang - \wang)}
\pgfmathsetmacro{\shad}{sqrt(\sw*\sw*\nw*\nw + \su*\su*\nr*\nr)}
\pgfmathsetmacro{\veclen}{13}

\begin{scope}[shift = {(40, 0)}]

\node[tag] at (-31, 33) {(b)};
\draw[black!30] (-31, -26) rectangle (31, 27);

\begin{scope}
\clip (-31, -26) rectangle (31, 27);

\begin{scope}[rotate = \wang]
  \fill[black!3] (-45, \bperp - 2.5*\kz) rectangle (45, \bperp + 2.5*\kz);
  \draw[wall] (-45, \bperp - 2.5*\kz) -- (45, \bperp - 2.5*\kz);
  \draw[wall] (-45, \bperp + 2.5*\kz) -- (45, \bperp + 2.5*\kz);
  \draw[wire] (-45, \bperp) -- (45, \bperp);
  \node[lab, anchor = south west, text = black] at (-27, \bperp + 0.2) {wire};
  \filldraw[fill = black!10, draw = black!45] (0,0) ellipse[x radius = \sw mm,
        y radius = \su mm];
\end{scope}

\pgfmathsetmacro{\roff}{21}
\foreach \sg in {-1, 1} {
  \coordinate (S) at (\nang:\sg*\shad);
  \draw[black!45] ($(S) + (\nang + 90:-2)$) -- ($(S) + (\nang + 90:\roff)$);
}
\draw[dimn, black!70] ($(\nang:-\shad) + (\nang + 90:\roff)$)
      -- ($(\nang:\shad) + (\nang + 90:\roff)$);
\node[sym, anchor = south east, fill = white] at
      ($(\nang:-\shad) + (\nang + 90:\roff) + (0.6, 0.4)$)
      {$2\sqrt{\un^{\top}\Sigma\,\un}$};

\draw[track, hitcol!40] ($(\nang + 90:-28)$) -- ($(\nang + 90:28)$);

\end{scope}

\draw[vec, black!80] (0,0) -- (\wang:\veclen) node[sym, anchor = west] {$\uw$};
\draw[vec, black!80] (0,0) -- (\wang - 90:\veclen)
node[sym, anchor = north east] {$\ud$};
\draw[vec, polcol] (0,0) -- (\hitang:\veclen) node[sym, anchor = south west] {$\urho$};
\draw[vec, polcol] (0,0) -- (\hitang - 90:\veclen)
node[sym, anchor = north west] {$\uphi$};
\draw[vec, hitcol] (0,0) -- (\nang:1.25*\veclen) node[sym, anchor = west] {$\un$};
\draw[vec, hitcol] (0,0) -- (\nang - 90:1.25*\veclen)
node[sym, anchor = north east] {$\uzeta$};
\draw[black!70] (\hitang - 90:5) arc[start angle = {\hitang - 90}, end angle = \wang,
      radius = 5mm];
\node[sym] at ({0.5*(\hitang - 90 + \wang)}:6.9) {$\psi$};
\node[hit] at (0,0) {};
\node[sym] at (\wang + 180:6) {$\Sigma$};

\end{scope}

\draw[extn] ($(-38, 0) + (\hitang:\hitrho*\sc) + (0, 2.6)$) -- (9, 27);
\draw[extn] ($(-38, 0) + (\hitang:\hitrho*\sc) + (0, -2.6)$) -- (9, -26);

\end{tikzpicture}
\caption{One tracker plane and the local frames at a hit, seen looking downstream.
\textbf{(a)} The six panels of a plane, three on the near upstream face (solid) and
three on the far downstream face (dashed). The faces are staggered by $30^{\circ}$, and
the remaining planes repeat this layout or its rotation by $60^{\circ}$. Straws are
drawn for the panel holding the hit, and the three black straws are one $C_{3}$ orbit,
with the offsets $\vec{s}$ and $g_{1}\vec{s}$ of proposition~\ref{prop:sixfold} marked.
The transverse circle of an illustrative track passes through the hit, which sits at
azimuth $\varphi$ and is enlarged in (b). \textbf{(b)} The hit on its straw, with the
angle $\psi$ of section~\ref{sec:methods:polar}. The circle normal $\un$ and the
tangent $\uzeta = \uz \times \un$ follow neither the wire nor the polar frame. An
illustrative covariance $\Sigma$ in the wire frame, at the measured anisotropy, has the
width $2\sqrt{\un^{\top}\Sigma\,\un}$ along $\un$, and its half-width, the per-hit
counterpart of $\sperp$, enters the circle-fit weight of equation~\eqref{eq:weight}.}
\label{fig:plane}
\end{figure}

Within a panel of the idealized geometry the straws are parallel chords, so the wire
direction is azimuthal and the drift direction radial at each chord's midpoint, and
rotated from there by $\psi$, the hit's azimuthal offset from its panel bisector, which
reaches $\arccos(380/700) = 57^{\circ}$ at the ends of the innermost straws
(figure~\ref{fig:plane}). With $\res = \mubar - y$ the residual of the delivered
prediction $\mubar = \sum_{k}\pi_{k}\vec{\mu}_{k}$, the prior-weighted mixture mean
(table~\ref{tab:config}), and with the basis evaluated at the truth position to keep
the frame independent of the model,
\begin{equation}
\resrho = \res \cdot \urho, \qquad \resphi = \res \cdot \uphi.
\end{equation}
Since $\{\urho, \uphi\}$ is orthonormal, the decomposition is a rotation, an element of
the frame group $SO(2)$ of proposition~\ref{prop:schur}, so its quadratic invariant is
preserved pointwise,
$(\Delta x)^{2} + (\Delta y)^{2} = \resrho^{2} + \resphi^{2} = r_{2D}^{2}$, and
residual magnitude is only re-attributed to a physical frame. The frame-closure audit
holds to $1.4\times10^{-16}$ (supplement~\cite{SupplementI}, section 4.2).

\subsection{Truncation-corrected core width}
\label{sec:methods:core}

The residuals are far from Gaussian. Most hits form a narrow core, and the hits placed
on the wrong side of the wire or outside their straw form tails millimeters wide
(section~\ref{sec:results}). A root-mean-square mixes the two populations, so a few
distant hits can outweigh the whole core. We therefore describe each residual component
by two kinds of number. The percentiles $\qsf$ and $\qnf$ of its absolute value and its
root-mean-square describe the whole distribution. The core width $\score$ measures how
precisely the network places the hits it gets right, and the core fraction counts those
hits. For a Gaussian the core width equals the standard deviation, which puts it on the
same footing as the $\SI{0.17}{\milli\meter}$ of classical drift
reconstruction~\cite{Mu2e:tracker} and the requirement $\sperp^{\mathrm{req}}$ of
section~\ref{sec:methods:transfer}.

Sigma clipping isolates the core. Seeded by the median absolute deviation and iterated
by keeping $|r-\mu| < k\sigma_{\mathrm{clip}}$, with $\sigma_{\mathrm{clip}}$ the
current clipped standard deviation, it converges below the true width even for a pure
Gaussian, because each iteration discards the tails of what remains. The shortfall can
be computed once and divided out. A standard normal truncated to $[-a, a]$ has
\begin{equation}
\mathrm{Var}\big(Z \mid |Z| < a\big) = 1 - \frac{2a\,\phi(a)}{2\Phi(a) - 1},
\end{equation}
with $\phi$ and $\Phi$ the standard normal density and distribution function. A window
set self-consistently at $\pm k\sigma_{\mathrm{clip}}$ has $a = k\Omega$, with
$\Omega = \sigma_{\mathrm{clip}}/\sigma_{\mathrm{true}}$, hence the converged ratio
$\Omegastar$ solves $\Omega^{2} = 1 - 2k\Omega\,\phi(k\Omega)/(2\Phi(k\Omega) - 1)$
whatever the true width. For $k = 2$ the positive root is unique, and the iteration
descends to it monotonically from the median-absolute-deviation seed, which sits at
$\Omega = 1$ for a Gaussian (supplement~\cite{SupplementI}, section 4.2). The root lies
at $a = 1.4515$, where $\Omegastar = 0.7257$, and a clip at $k = 2$ left uncorrected
would therefore report $73\%$ of the true width.

The reported $\score$ is the converged clipped standard deviation divided by
$\Omegastar$, so for a Gaussian it returns the standard deviation itself. The core mean
$\mu_{\mathrm{core}}$ and the core fraction are the mean and the share of the hits
inside the converged window. A Gaussian keeps $85.3\%$ of its hits there. If the window
keeps more than $90\%$, the distribution has no distinct core and the correction is
meaningless. That validity flag is the dagger convention of table~\ref{tab:grid} in
section~\ref{sec:ablation}.

\subsection{Uncertainties and reproducibility}
\label{sec:methods:uncertainty}

Hits within a track share context and are strongly correlated, so hit-level resampling
would understate uncertainties by as much as $\sqrt{32}$. An ensemble's error bar is
its seed spread. A single run's error bar is an event-level bootstrap, which draws
$200$ replicas of the test set by resampling its events with replacement and recomputes
the full metric set on each.

That estimator holds the initialization fixed and therefore measures test-set sampling
error alone. Initialization variance enters as a separate and substantial component,
and it is the one that governs any comparison between two trained models.
Section~\ref{sec:bought:seeds} measures this spread across twelve independently seeded
trainings, setting the resolution for every model-versus-model comparison.

Each training draws one network from a distribution over initializations, data orders
and floating-point rounding. How many draws a claim needs depends on the
claim~\cite{Colas:2018, Bouthillier:2021}. Since a seed fixes the initialization and
the minibatch order, we use seed, training and run interchangeably. Three trainings
rerun for two epochs with their original seeds matched the originals to within
$10^{-5}$ in validation loss after the first epoch, and the difference grew by a factor
of $6$ to $45$ over the second, as reordered floating-point sums produce. Training can
amplify such perturbations to the spread of a seed change~\cite{Summers:2021}. How far
ours does so remains open, and nothing below depends on the answer.

Comparative claims are therefore quoted against the seed scatter, never as bootstrap
intervals on one run. Any single-run number on a tail-sensitive metric carries an
unstated seed scatter of up to $26\%$ (section~\ref{sec:bought:seeds}), and where such
a number appears we say so at the point of use. Two ensembles differ resolvably when
Welch's statistic~\cite{Welch:1947} exceeds its $97.5\%$ quantile at the
Welch--Satterthwaite degrees of freedom. Section~\ref{sec:bought:timing} applies this
test, and there the quantile lies between $2.07$ and $2.15$.

All twelve trainings finished without a fallback checkpoint or a non-finite value. We
give every ensemble statistic as a mean and standard deviation over all twelve and add
the median and range for the headline quantities. At $n = 12$ the $95\%$ interval of
the seed spread itself runs from $0.71$ to $1.70$ times its estimate. Since twelve
trainings per arm resolve a difference of $1.2$ seed spreads with $80\%$ power, we
report unresolved differences between arms only as observations. Section 6 of the
supplement~\cite{SupplementI} sets out what each statistic asks, derives these figures
and tabulates every seed.

We compute every derived quantity from unrounded values. A quantity defined on a single
training, such as a ratio of two widths, we form in each training before taking the
ensemble mean and spread. We round only the quoted value, following the convention of
the Particle Data Group~\cite{PDG:2026}, which section 4.2 of the
supplement~\cite{SupplementI} sets out.

\subsection{From position resolution to momentum resolution}
\label{sec:methods:transfer}

In a uniform axial field and without energy loss, a charged particle projects to a
circle with $\pT = 0.3\,B\,R$ (GeV/$c$, with $R$ in m and $B = \SI{1}{\tesla}$ here),
so $\dRR = \dpT/\pT$ identically. Momentum errors are converted to MeV/$c$ at
$\pT = \SI{80.1}{\MeVc}$, the value this relation gives at the median truth radius of
the test events, $\SI{267}{\milli\meter}$. Converting a position resolution into a
momentum resolution needs the sensitivity of a circle fit to perpendicular hit error,
measured on this sample's truth hits as the median over test events of the fit's linear
response to Gaussian errors along the circle normal (median $N = 32$ over a
$154^{\circ}$ arc, scattering included),
\begin{equation}
\sdpT\,[\mathrm{MeV}/c] = 0.158 \times \sperp\,[\mathrm{mm}].
\label{eq:transfer}
\end{equation}
A Monte Carlo of the fits reproduces it to $1\%$, and it is linear to within $3\%$ over
$\sperp \in [0.25, 3]\,\si{\milli\meter}$. The Mu2e requirement of $\SI{0.180}{\MeVc}$
is set on total momentum $p$, and since the fractional error on $p$ is that on $\pT$
combined in quadrature with the error on the pitch, it implies
$\sdpT \leq 0.180\,\pT/p = 0.180\sqrt{1 - t_{z}^{2}} = \SI{0.1417}{\MeVc}$ at the
median $|t_{z}| = 0.617$ of the test events, a ceiling reached only for a perfectly
measured pitch. Through equation~\eqref{eq:transfer} this requirement corresponds to
$\sperp^{\mathrm{req}} = \SI{0.898}{\milli\meter}$. It applies to the full tracker and
here sets the scale for the hit-error contribution.

The constant depends on the configuration. On the same events, halving the hits over
the same arc raises it by a factor $1.40$, near the $1.34$ of Gluckstern's small-arc
scaling $\sigma(1/R) \propto \sperp L^{-2}\sqrt{720/(N+4)}$~\cite{Gluckstern:1963},
with $L$ the transverse length of the measured arc, so it holds for this sample and is
not a universal conversion.

One property of the construction is essential to what equation~\eqref{eq:transfer}
measures. Fitting truth and predicted hits over the same hits means the
multiple-scattering realization is common to both radii and largely cancels in $\dRR$,
so the quantity reported is specifically the \emph{hit-error contribution} to momentum
resolution, the part the model controls, and not a full momentum resolution. The
fitting procedure is specified in section~\ref{sec:results:sigma}.

\section{A \texorpdfstring{$\tzero$}{t0}-invariant timing representation}
\label{sec:timing}

\subsection{Why the event start time is not a feature}

A hit's drift time is defined relative to $\tzero$, the moment the particle was
produced, but the straw electronics record only raw threshold crossings and cannot
measure $\tzero$ directly. In the Mu2e pipeline it is reconstructed later from time
clustering and calorimeter inputs. Supplying it as a feature would demand of the
apparatus something it does not produce, and would make the reconstruction depend on a
quantity a later stage is supposed to determine. It is a latent nuisance parameter, and
the representation should quotient out the start time instead of taking it as an input.

\subsection{Derivation}

From equation~\eqref{eq:endtimes}, two combinations follow immediately,
\begin{equation}
\dt_{i} = t^{\mathrm{cal}}_{i} - t^{\mathrm{hv}}_{i} = \frac{2\ell_{i}}{v},
\qquad
\frac{t^{\mathrm{cal}}_{i} + t^{\mathrm{hv}}_{i}}{2}
 = \underbrace{\tzero}_{\text{common}} + \tau_{i} + t^{\mathrm{drift}}_{i}
   + \frac{L_{i}}{2v}.
\label{eq:combinations}
\end{equation}
The difference is free of $\tzero$ by construction, and in the mean $\tzero$ enters as
an additive constant common to every hit, so subtracting any location statistic of the
event removes it exactly,
\begin{equation}
\ttil_{i} = \frac{t^{\mathrm{cal}}_{i} + t^{\mathrm{hv}}_{i}}{2}
    - \operatorname*{med}_{j}\!\left(
      \frac{t^{\mathrm{cal}}_{j} + t^{\mathrm{hv}}_{j}}{2}\right)
        = \Big(\tau_{i} + t^{\mathrm{drift}}_{i} + \frac{L_{i}}{2v}\Big)
      - \operatorname*{med}_{j}\!\left(\tau_{j} + t^{\mathrm{drift}}_{j}
      + \frac{L_{j}}{2v}\right).
\label{eq:ttilde}
\end{equation}
Wire lengths differ, so $L_{i}/2v$ survives, but as a function of the straw the
identifier names, so neither the wire length nor the propagation speed need be known.

\begin{proposition}[The reduction is a quotient]
\label{prop:invariance}
Let $(\mathbb{R},+)$ act on the readout by the global translation
$T_{c}: t^{\mathrm{cal}}_{i} \mapsto t^{\mathrm{cal}}_{i} + c$ and
$t^{\mathrm{hv}}_{i} \mapsto t^{\mathrm{hv}}_{i} + c$ for all $i$, which is the action
generated by an unknown $\tzero$. The target is invariant under this action while the
raw end times are not. The map
$(t^{\mathrm{cal}}, t^{\mathrm{hv}}) \mapsto (\ttil, \dt)$ of
equations~\eqref{eq:combinations} and~\eqref{eq:ttilde} is the quotient by that action,
and $(\ttil,\dt)$ is a maximal invariant, through which every $T_{c}$-invariant
function of the raw times factors. Exact removal of the orbit direction is therefore
lossless for any $T_{c}$-invariant estimator. Inside the live gate, away from its
edges, the quotient discards nothing predictive for a flat start-time density, and at
most $0.06$~nats per hit for the exponential decay of stopped muons
(supplement~\cite{SupplementI}, section 1.3).
\end{proposition}

This is the first row of table~\ref{tab:groups}, the favorable case, and the
proposition makes the feature portable. Any detector with an unknown event start
requires a quotient of this kind, whereas raw times encode the microbunch structure of
one particular experiment.

\paragraph{Why the median and not the mean.}
Both remove $\tzero$ exactly. The median is preferred for subsequent studies, where
under uncorrelated-hit injection the mean is dragged without bound, whereas the median
has a $50\%$ breakdown point.

\paragraph{Numerical motivation.}
Raw end times span $449$ to $\SI{1731}{\nano\second}$, while the physics, being a drift
time of $0$ to $\SI{40}{\nano\second}$ and a time-of-flight spread of $5$ to
$\SI{10}{\nano\second}$, occupies about $\SI{50}{\nano\second}$. The informative signal
is about $4\%$ of the dynamic range, and the quotient lets standardization give it unit
scale.

\paragraph{The scatter of the reference.}
The median is a statistic of the event, so the $\ttil_{i}$ of an event share an offset
scattering by $\approx \Delta_{\mathrm{drift}}/(2\sqrt{N})$ between events for drift
times uniform over a range $\Delta_{\mathrm{drift}}$, about $\SI{3.5}{\nano\second}$,
or $\SI{0.18}{\milli\meter}$ at $\SI{51}{\micro\meter}/\si{\nano\second}$, for
$\Delta_{\mathrm{drift}} \approx \SI{40}{\nano\second}$ and $N = 32$. The hits estimate
this offset as a track fit estimates $\tzero$, so it does not set a floor on the
resolution. One median per event also assumes one $\tzero$ per event, so under
multi-track running this becomes a per-time-cluster operation, and the breakdown point
of the median is what allows it to survive contamination.

Whether the quotient is worth taking is a separate question, answered in
section~\ref{sec:bought:timing}.

\section{Impact of the design choices}
\label{sec:bought}

With the construction complete, this section supplies the measured comparisons,
beginning with the reproducibility of the pipeline.

\subsection{Run-to-run reproducibility}
\label{sec:bought:seeds}

Table~\ref{tab:seedscatter} measures the initialization component directly, over twelve
independently seeded trainings of the delivered configuration of
section~\ref{sec:model}.

\begin{table}[!htbp]
\centering\small
\caption{Seed-to-seed scatter over twelve independently seeded trainings of the
delivered configuration (section~\ref{sec:model}), ordered by reproducibility; the
values themselves are in table~\ref{tab:standing}. A relative spread is not meaningful
for the two core means, whose seed averages are not resolved.
Finding~\ref{res:seedscatter} singles out the two bold quantities}
\label{tab:seedscatter}
\begin{tabular}{lcc}
\toprule
metric & seed sd & relative \\
\midrule
core fraction, drift direction    & $0.027$                    & $3.7\%$ \\
$\qsfrho$                         & $\SI{0.12}{\milli\meter}$  & $6.7\%$ \\
tail fraction ($r_{2D} > \Rstraw$) & $0.04$                    & $7.2\%$ \\
$\qnfphi$                         & $\SI{0.9}{\milli\meter}$   & $8.3\%$ \\
$\mathrm{RMS}_{\varphi}$          & $\SI{0.6}{\milli\meter}$   & $8.6\%$ \\
$\qnfrho$                         & $\SI{0.5}{\milli\meter}$   & $9.8\%$ \\
$\scorerho$ (drift direction)     & $\SI{0.16}{\milli\meter}$  & $\mathbf{10.8\%}$ \\
anisotropy $\scorephi/\scorerho$  & $0.26$                     & $11.1\%$ \\
$\sdpT$ core, unweighted         & $\SI{0.09}{\MeVc}$         & $11.5\%$ \\
$\qsfphi$                         & $\SI{0.5}{\milli\meter}$   & $12.2\%$ \\
$\mathrm{RMS}_{2D}$              & $\SI{1.4}{\milli\meter}$   & $15.1\%$ \\
$\scorephi$ (wire direction)      & $\SI{0.6}{\milli\meter}$   & $16.3\%$ \\
$\dpT$ bias                       & $\SI{0.11}{\MeVc}$         & $\mathbf{23\%}$ \\
$\mathrm{RMS}_{\rho}$             & $\SI{1.5}{\milli\meter}$   & $26\%$ \\
\midrule
$\mcorephi$                       & $\SI{0.19}{\milli\meter}$  & not resolved \\
$\mcorerho$                       & $\SI{0.31}{\milli\meter}$  & not resolved \\
\bottomrule
\end{tabular}
\end{table}

\begin{finding}[Validation likelihood ranks the runs]
\label{res:seedscatter}
Over twelve trainings the sigma-clipped core widths and the quantiles reproduce to $7$
to $16\%$, the root-mean-square residuals to $9$ to $26\%$ and the signed momentum bias
to $23\%$. The drift-direction core width runs from $1.305$ to
$\SI{1.783}{\milli\meter}$, with a median of $\SI{1.39}{\milli\meter}$ below the mean
of $\SI{1.46}{\milli\meter}$, so the headline quantities carry their median and range
as well. The core width falls as the cost-weighted accuracy of
section~\ref{sec:results:lr} rises, at a Spearman coefficient of $-0.91$, and the best
validation loss orders the runs as that accuracy does, at $-0.92$.
\end{finding}

\begin{figure}[!htbp]
\centering
\includegraphics[width=0.92\linewidth]{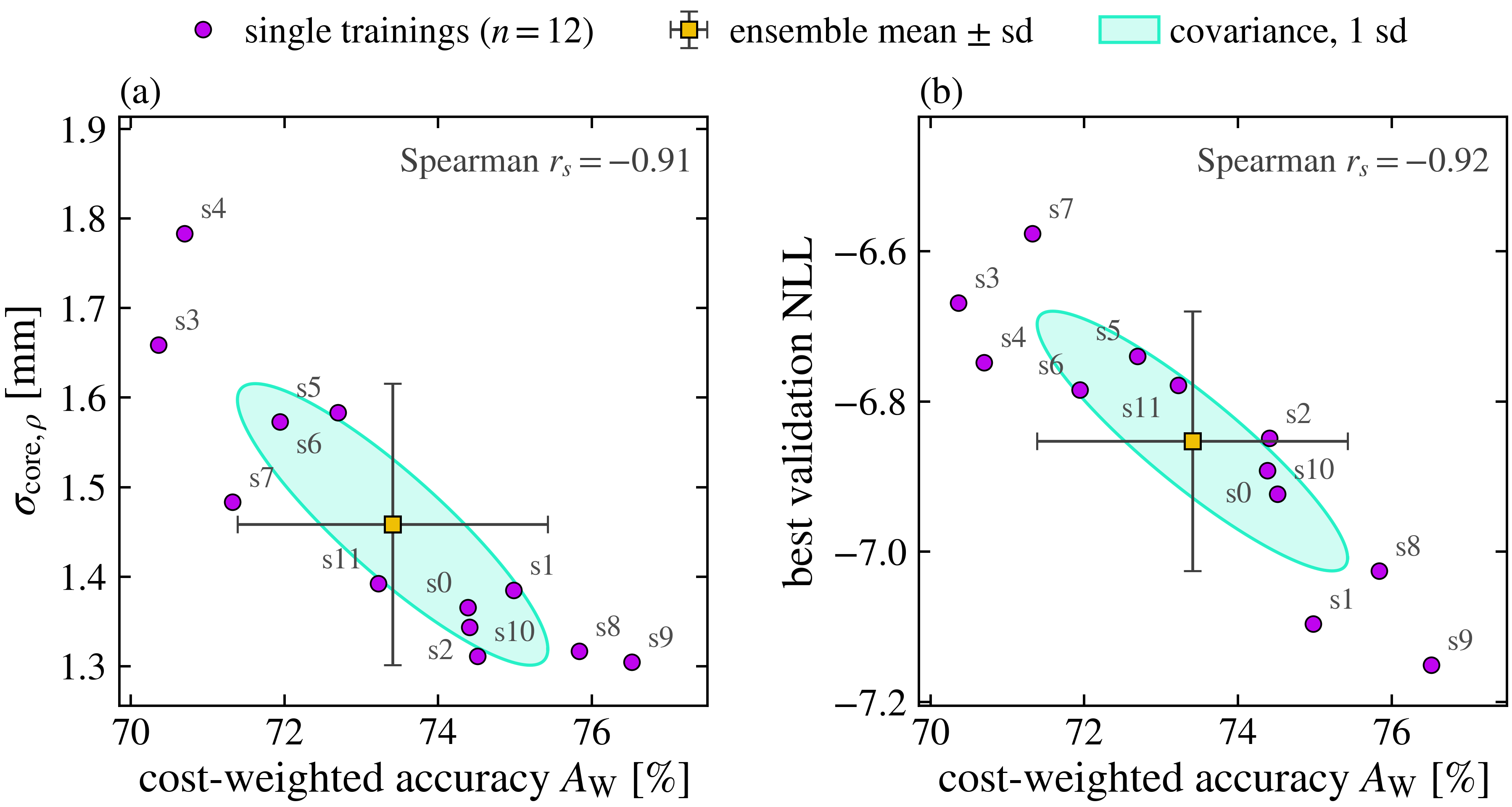}
\caption{The twelve trainings of the delivered configuration against the cost-weighted
accuracy $\Acost$ of section~\ref{sec:results:lr}, labeled by seed. The gold square
marks the mean of the twelve, with bars of one seed standard deviation in each
coordinate, the values of supplement~\cite{SupplementI}, section 6.4. The teal ellipse
is the one-standard-deviation contour of their covariance. \textbf{(a)} The
drift-direction core width $\scorerho$. \textbf{(b)} The best validation negative
log-likelihood of each training, in the scaled target units of training}
\label{fig:runs}
\end{figure}

Figure~\ref{fig:runs} draws the twelve runs, ranked by a validation that never uses the
test set.

The outward-signed wire offset of supplement~\cite{SupplementI}, section 3.1, shows why
one training's error bar cannot replace the seed scatter. Twelve single runs report
that quantity with $t$-statistics from $-61$ to $+81$ against their own internal
errors. Six runs put the wires inward, five outward and one at neither. Their spread
reaches forty typical internal errors.

\subsection{The timing quotient}
\label{sec:bought:timing}

Table~\ref{tab:reparam} compares the two timing representations with everything else
held fixed.

\begin{table}[!htbp]
\centering\small
\caption{Effect of the timing reparameterization, all else held fixed, grouped by frame
direction. Each column gives the mean and standard deviation over twelve independently
seeded trainings, and the reparameterized column repeats the ensemble of
table~\ref{tab:standing}. The change compares the two means, with its standard error,
and Welch's $t$ is in bold where it resolves (section~\ref{sec:methods:uncertainty}).
Supplement~\cite{SupplementI}, section 6.5, adds the rank test and the spread ratios.
Polar components, core widths and quantiles are those of section~\ref{sec:methods}}
\label{tab:reparam}
\begin{tabular}{lcccc}
\toprule
 & raw end times & reparameterized & change [\%] & $t$ \\
\midrule
\multicolumn{5}{l}{\textit{Drift direction}} \\
$\scorerho$ [mm]                      & $1.62 \pm 0.13$
    & $1.46 \pm 0.16$  & $-9.7 \pm 3.5$  & $\mathbf{-2.7}$ \\
$\mcorerho$ [mm]                      & $-0.18 \pm 0.21$
    & $-0.07 \pm 0.31$ & not resolved    & $+1.1$ \\
$\qsfrho$ [mm]                        & $2.01 \pm 0.14$
    & $1.81 \pm 0.12$  & $-9.7 \pm 2.5$  & $\mathbf{-3.7}$ \\
$\qnfrho$ [mm]                        & $5.2 \pm 0.4$
    & $4.6 \pm 0.5$    & $-9.9 \pm 3.2$  & $\mathbf{-3.0}$ \\
$\mathrm{RMS}_{\rho}$ [mm]            & $6.4 \pm 1.6$
    & $5.7 \pm 1.5$    & $-11 \pm 9$     & $-1.1$ \\
\addlinespace
\multicolumn{5}{l}{\textit{Wire direction}} \\
$\scorephi$ [mm]                      & $3.5 \pm 0.5$
    & $3.4 \pm 0.6$    & $-3 \pm 6$      & $-0.43$ \\
$\mcorephi$ [mm]                      & $+0.12 \pm 0.28$
    & $-0.07 \pm 0.19$ & not resolved    & $-1.9$ \\
$\qsfphi$ [mm]                        & $4.5 \pm 0.5$
    & $4.4 \pm 0.5$    & $-3 \pm 5$      & $-0.64$ \\
$\qnfphi$ [mm]                        & $10.8 \pm 0.8$
    & $10.3 \pm 0.9$   & $-4.3 \pm 3.0$  & $-1.4$ \\
$\mathrm{RMS}_{\varphi}$ [mm]         & $9.0 \pm 0.5$
    & $6.9 \pm 0.6$    & $-23.0 \pm 2.3$ & $\mathbf{-9.1}$ \\
\addlinespace
\multicolumn{5}{l}{\textit{Combined and momentum}} \\
$\mathrm{RMS}_{2D}$ [mm]             & $11.1 \pm 1.4$
    & $9.0 \pm 1.4$    & $-19 \pm 5$     & $\mathbf{-3.7}$ \\
Outlier hits ($r_{2D} > \SI{50}{\milli\meter}$) & $930 \pm 90$
    & $454 \pm 32$ & $-51.0 \pm 1.7$ & $\mathbf{-17}$ \\
$\sdpT$ core, unweighted [MeV/$c$]   & $0.79 \pm 0.07$
    & $0.77 \pm 0.09$  & $-2 \pm 4$      & $-0.54$ \\
\bottomrule
\end{tabular}
\end{table}

We compared the two ensembles of twelve trainings metric by metric, against the scatter
between trainings. Along the drift direction the quotient narrows the core width by
$(9.7 \pm 3.5)\%$ and the sixty-eighth and ninety-fifth percentiles by
$(9.7 \pm 2.5)\%$ and $(9.9 \pm 3.2)\%$. Each of these three changes resolves against
the scatter between trainings. Along the wire the core width and both quantiles move by
only $3$ to $4\%$, inside that scatter. The root-mean-square residual along the wire, a
measure of the far tail, falls by $(23.0 \pm 2.3)\%$. The combined root-mean-square
residual falls by $(19 \pm 5)\%$, and the count of hits reconstructed more than
$\SI{50}{\milli\meter}$ from their true position halves, from $930 \pm 90$ to
$454 \pm 32$. On that count and on the root-mean-square residual along the wire, every
delivered training lies below every raw-time training. The momentum core width changes
by $(-2 \pm 4)\%$, inside the scatter. The quotient therefore narrows the
drift-direction core and cuts the far tail. Along the wire, it moves the core by less
than the scatter. Pairing the trainings by seed changes none of these verdicts
(supplement~\cite{SupplementI}, section 6.5).

An explicit time-division channel would favor the wire direction, since $\dt$ carries
the coordinate along the wire. The resolved fall of $\mathrm{RMS}_{\varphi}$ fits such
a channel. Two ensembles of outputs cannot show that the network actually uses one.
Coverage, defined as the fraction of hits inside the model's own covariance ellipse at
a given level, barely changes. The delivered model falls short of the nominal $95$ and
$99\%$ levels by $1.6$ and $1.8$ seed spreads (table~\ref{tab:standing}). At every
level, by Welch's $t$, the quotient changes coverage by less than the scatter between
seeds (supplement~\cite{SupplementI}, section 6.5).

The case for adopting the quotient does not rest on these gains.
Proposition~\ref{prop:invariance} settles the question of cost, and
section~\ref{sec:timing} gives the reasons of principle. What table~\ref{tab:reparam}
adds is that every width and quantile moves in the favorable direction, and that the
drift-direction core, both its quantiles and three measures of the far tail resolve.

The two core means are the entries to watch, for what they rule out. Their shifts in
table~\ref{tab:reparam} stay inside the seed noise. Over the twelve seeds of the
delivered configuration the ensemble resolves neither mean, the drift direction at
$\SI{-0.07 \pm 0.09}{\milli\meter}$ and the wire direction, by coincidence, at the same
$\SI{-0.07 \pm 0.05}{\milli\meter}$ (standard errors). The individual trainings
disagree, with drift-direction core means from $-0.49$ to $\SI{+0.56}{\milli\meter}$.
The bootstrap of each training resolves its own core mean in eleven of the twelve.

Could a uniform per-hit offset produce the signed momentum bias of
table~\ref{tab:standing}? If it did, displacing the hits of each training radially by
that training's core mean would move the fitted momentum by about the bias. We tested
this in two ways. Displacing every truth hit radially by its training's core mean and
refitting moves $\dpT$ by $-0.10$ to $\SI{+0.12}{\MeVc}$, with both signs. The measured
bias lies between $0.31$ and $\SI{0.63}{\MeVc}$ in every training. Across the twelve
trainings the bias regressed on the core mean has a slope of
$\SI{-0.05 \pm 0.11}{\MeVc}$ per millimeter (standard error), against the $+0.21$ that
a per-hit cause would give ($p = 0.041$). The signed momentum bias therefore does not
come from a uniform per-hit offset. The companion paper traces it to an event-level
mode.

\subsection{The joint identifier table}
\label{sec:bought:topology}

Proposition~\ref{prop:sixfold} says the straw table of a factorized identifier has zero
main effect on the transverse wire position. Table~\ref{tab:topology} puts the four
parameterizations against one another with everything else fixed.

\begin{table}[!htbp]
\centering\small
\caption{Index representations, all else fixed, in the metrics of
section~\ref{sec:methods}. Each column gives the mean and standard deviation over seeds
$0$ to $2$, and the joint column takes the first three of the twelve raw-time trainings
of table~\ref{tab:reparam}. All four columns are measured under raw end times, so the
comparison is controlled; the delivered configuration adds the timing quotient of
section~\ref{sec:timing}}
\label{tab:topology}
\begin{tabular}{lcccc}
\toprule
 & factorized & joint & joint, init $0.02$ & both \\
\midrule
$\qsfrho$ [mm]        & $4.6 \pm 2.0$
    & $1.86 \pm 0.09$ & $2.1 \pm 0.6$ & $4.9 \pm 0.9$ \\
$\scorerho$ [mm]      & $1.60 \pm 0.29$
    & $1.51 \pm 0.11$ & $1.5 \pm 0.4$ & $1.71 \pm 0.10$ \\
$\mcorerho$ [mm]      & $-1.33 \pm 0.29$
    & $-0.110 \pm 0.029$ & $-0.3 \pm 0.6$ & $-1.40 \pm 0.13$ \\
$\sdpT$ core, unweighted [MeV/$c$] & $1.4 \pm 0.4$
    & $0.749 \pm 0.032$ & $0.9 \pm 0.4$ & $1.55 \pm 0.26$ \\
\bottomrule
\end{tabular}
\end{table}

The joint table gives the best column of table~\ref{tab:topology}. Against it, the
factorized and combined parameterizations raise $\qsfrho$ by factors of $2.5$ and $2.7$
and the momentum width by factors of $1.9$ and $2.1$. The ordering holds in every
training. Each of the six factorized and combined trainings does worse than each of the
three joint ones, in $\qsfrho$ and in $\sdpT$ alike. Three trainings per column are
nonetheless too few to fix the size of the gap. The factorized and combined columns
scatter from seed to seed $21$ and $9.3$ times as widely as the joint one on $\qsfrho$.
Against that scatter, with the three comparisons counted together, every gap in
$\qsfrho$ stays short of $95\%$ confidence. Section 6.7 of the
supplement~\cite{SupplementI} gives the tests.

The extra error does not come from a wider core. Under the factorized and combined
parameterizations the core width grows by $6$ and $13\%$, within the scatter between
seeds. The core moves instead. Its center lies $\SI{1.33 \pm 0.29}{\milli\meter}$ and
$\SI{1.40 \pm 0.13}{\milli\meter}$ inward of the true hit, twelve and thirteen times
the $\SI{0.110 \pm 0.029}{\milli\meter}$ of the joint column. This shift stands out
even against each column's own scatter (supplement~\cite{SupplementI}, section 6.7). A
factorized identifier thus biases the predicted positions, as
proposition~\ref{prop:sixfold} leads one to expect of a network that must assemble each
wire's direction from separate tables. Both the displaced core and its heavier tail
raise $\qsfrho$. Since the core width responds to neither, $\qsfrho$ is the metric that
shows the cost.

Carrying both parameterizations does no better than the factorized one alone. To find
out why, we ran an ablation on the trained combined and joint models
(supplement~\cite{SupplementI}, section 6.7). In each model we replaced the output of
one embedding table by its average over the test hits, erasing what that table says
about each channel with every other input unchanged, and we measured how far $\qsfrho$
grows. In the joint model, removing the joint table raises $\qsfrho$ from $1.9$ to
about $\SI{810}{\milli\meter}$, so that table carries the prediction. In the combined
model, removing the same table changes $\qsfrho$ by at most $\SI{0.004}{\milli\meter}$
in every seed. Removing its marginal tables instead raises $\qsfrho$ by
$\SI{690 \pm 50}{\milli\meter}$. The trained combined model therefore predicts through
its marginal tables and ignores its joint table, whose contribution to the network's
input ends training with a seventh of the spread it reaches in the joint model. The
starting point is consistent with this outcome. At initialization the joint table
supplies $18\%$ of the embedding variance of the combined model against $46\%$ in the
joint model. The marginal tables start out dominant, and the network learns to do
without the joint one.

The third column tests a remedy for the rarely hit straws of
section~\ref{sec:model:topology}. A row of the joint table that sees few hits stays
close to its random starting value, and at a standard deviation of $1$ that value feeds
noise into every prediction in its straw. A start near zero should keep such a row
quiet, so we trained the joint model with its table initialized at a standard deviation
of $0.02$ and asked whether it predicts better or trains more repeatably. It achieves
neither. On average its predictions match those of the joint column within the scatter
between seeds. Training becomes far less repeatable. The three trainings scatter $6.5$
times as widely as the joint ones on $\qsfrho$ and $11$ times on $\sdpT$. Two of them
match the joint column, and the third ends with a $\qsfrho$ half again as large as the
joint mean. A small initialization therefore makes the outcome depend on the seed.

\subsection{What the density head is actually doing}
\label{sec:bought:density}

Section~\ref{sec:formulation:density} argued that a mixture density can represent both
lobes of equation~\eqref{eq:condmean} at once. Whether the trained model uses that
capacity is a separate question, and it does not.

\begin{finding}[The delivered mixture acts as a hard gate]
For almost every hit, one mixture component carries nearly all the weight. Over the
twelve seeds, the fifth percentile of the largest weight $\pi_{\max}$ is
$0.992 \pm 0.015$, and per-hit normalized mixture entropy is
$H(\pi_{i})/\log \Kcomp = 0.006 \pm 0.004$. Because different hits use different
components, the normalized usage entropy is
$H(\bar{\pi})/\log \Kcomp = 0.766 \pm 0.033$, which puts about
$\Kcomp_{\mathrm{eff}} = \Kcomp^{H(\bar{\pi})/\log \Kcomp} \approx 6$ of ten components
in use. Each hit thus nearly fixes its component. Bounded by the usage entropy, the
hit-component mutual information
$I(\mathrm{hit};k) = H(\bar{\pi}) - \langle H(\pi_{i})\rangle$ reaches
$I(\mathrm{hit};k)/\log \Kcomp = 0.759 \pm 0.034$, capturing $98$ to $99.6\%$ of it in
every seed. Acting as a hard gate, the mixture effectively reduces each hit's density
to a single Gaussian.
\end{finding}

Provided the grid's density cells gate as the delivered model does, the advantage of
the density head over the point losses of section~\ref{sec:ablation} therefore cannot
come from multimodality. The likeliest source is the $1/\sigma^{2}$ weighting implicit
in the Gaussian likelihood~\cite{Nix:1994, Kendall:2017}. Essentially, the gradient
$\partial\Loss/\partial\mu = \Sigma^{-1}(\mu-y)$ applies the Fisher metric of the
predicted density, whereas squared error uses the identity metric regardless of how
well each hit is measured. Section~\ref{sec:results:sigma} measures the consequence of
the model delivering one Gaussian per hit and giving no warning when wrong.

\section{The scaling and loss ablation}
\label{sec:ablation}

\subsection{Design}

Sections~\ref{sec:representation}, \ref{sec:model} and~\ref{sec:timing} fixed $\gx$,
$\gy$ and $\Hclass$, two of those choices motivated by symmetry
(propositions~\ref{prop:schur} and~\ref{prop:sixfold}) and one by a quotient
(proposition~\ref{prop:invariance}). The objective remains free and
proposition~\ref{prop:degeneracy} predicts the distinct behavior of the two axes. The
representation axis offers no leverage on the drift reflection because
equation~\eqref{eq:z2sym} survives every invertible $\gy$, as it does every $\gx$. In
contrast, the objective axis provides leverage because a loss selects a functional of
$p(y \mid \vec{x})$, and different functionals treat a symmetric bimodal law very
differently.

We measure the two axes with a $3 \times 3$ grid over target scalings and loss
paradigms, fixing the optimizer, the schedule, the data splits and an earlier $\Hclass$
with the factorized embedding. The grid is confirmatory, testing the choices the
propositions motivate.

The three scalings span the two mathematically distinct families. Two are affine,
$\gy(y) = ay+b$, with a globally constant Jacobian, namely a min-max scaling to $\pm3$
(mm3) and a $z$-score standardization (zsc). Affine maps are lossless and stable under
inversion, and they transport hyperparameters, so a numerical threshold denotes the
same physical distance everywhere. The third is a Yeo-Johnson power
transform~\cite{YeoJohnson:2000} (yj), a smooth diffeomorphism whose Jacobian is
coordinate dependent, reshaping a heavy-tailed marginal toward a Gaussian at the cost
of a purely local stretch.

The three losses span the three functionals of section~\ref{sec:formulation}. Squared
error targets the conditional mean, Huber targets an M-estimator lying between the mean
and the median, and the mixture likelihood of equation~\eqref{eq:mdn} targets the
conditional density. Only the output head differs between paradigms, with $\Dtar$
coordinates for the point losses and the mixture parameters for the density loss. Each
run is defined by one configuration file, seed included, with no code changes between
cells.

\subsection{Outcome}

\begin{table}[!htbp]
\centering\small
\caption{The $3\times3$ ablation, in the core widths and quantiles of
section~\ref{sec:methods} but for the Cartesian $\Delta x$ component
(section~\ref{sec:formulation:anisotropy}). Uncertainties are the seed spread where two
seeds exist and the event bootstrap otherwise. The bootstrap holds the initialization
fixed, so it leaves out the scatter between trainings, which the two-seed cells put at
$9\%$ of their core widths. A single-seed value keeps the digits its bootstrap
supports. A dagger ($\dagger$) marks cells whose clip window retained over $90\%$ of
hits, where no distinct core exists and $\score$ is not a core width}
\label{tab:grid}
\begin{tabular}{lccccc}
\toprule
cell & $\score$ [mm] & $\qsf$ [mm] & $\qnf$ [mm] & tail $r_{2D} > \SI{2.5}
{\milli\meter}$ [\%] & seeds \\
\midrule
mm3 + MSE   & $12.22 \pm 0.12^{\dagger}$ & $11.24$ & $20.39$ & $99.803$ & 1 \\
mm3 + Huber & $11.70 \pm 0.04^{\dagger}$ & $10.403$ & $19.43$ & $97.14$ & 1 \\
mm3 + MDN   & $2.20 \pm 0.19$ & $3.3 \pm 0.4$ & $9.6 \pm 0.6$ & $61.4 \pm 3.0$ & 2 \\
zsc + MSE   & $8.47 \pm 0.04$ & $9.369$ & $21.01$ & $96.512$ & 1 \\
zsc + Huber & $6.619 \pm 0.029$ & $7.736$ & $16.14$ & $95.37$ & 1 \\
zsc + MDN   & $3.20 \pm 0.30$ & $4.7 \pm 0.6$ & $11.7 \pm 1.2$ & $72 \pm 5$
& 2 \\
yj + MSE    & $11.74 \pm 0.04^{\dagger}$ & $10.660$ & $19.79$ & $98.462$ & 1 \\
yj + Huber  & $14.27 \pm 0.05^{\dagger}$ & $12.65$ & $20.48$ & $98.660$ & 1 \\
yj + MDN    & $3.158 \pm 0.022$ & $4.352$ & $11.67$ & $74.31$ & 1 \\
\bottomrule
\end{tabular}
\end{table}

\begin{figure}[!htbp]
\centering
\includegraphics[width=\textwidth]{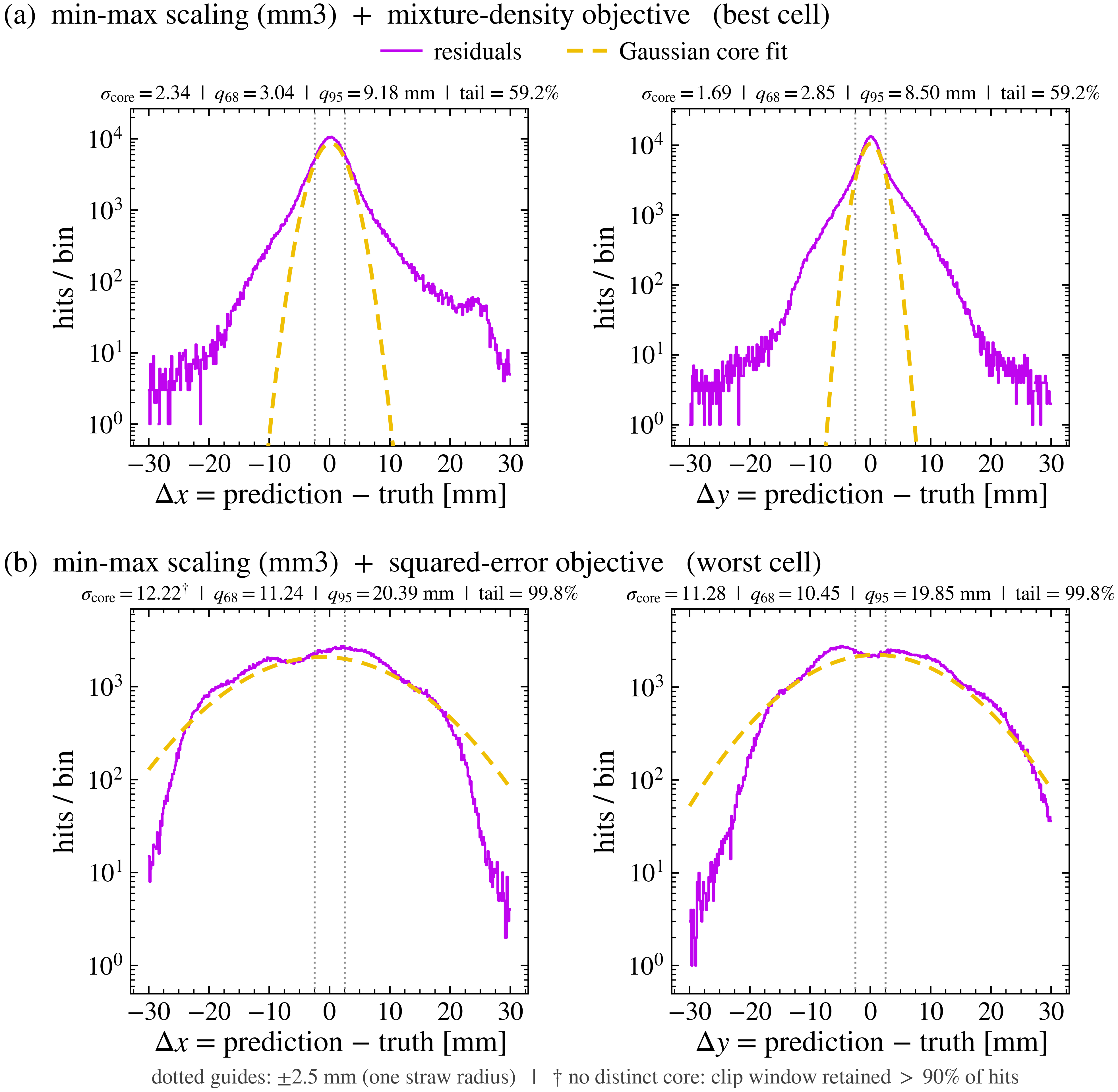}
\caption{Per-axis residual distributions for the best cell of the $3\times3$ grid and
the worst cell sharing its target scaling, on a logarithmic scale, with Gaussian core
fits (section~\ref{sec:methods:core}) and dotted guides at one straw radius. Both cells
share the target scaling, so the objective is the only variable. The density objective
yields a sharp core with tails; squared error yields one broad blur with
$\score \approx \qsf$ ($12.22$ against $\SI{11.24}{\milli\meter}$), the absence of a
core. Each panel is one seed, whereas table~\ref{tab:grid} quotes the two-seed mean for
the density cell}
\label{fig:grid_residuals}
\end{figure}

In table~\ref{tab:grid} the objective axis dominates the representation axis because it
decides whether a resolvable core exists, one narrower than the $\SI{5}{\milli\meter}$
straw. Every density cell has one (figure~\ref{fig:grid_residuals}), whereas four of
the six point cells carry the dagger of section~\ref{sec:methods:core} and the other
two stop at $6.619$ and $\SI{8.47}{\milli\meter}$. For statistics defined identically
across all nine cells, the objective gap yields a factor of $1.6$ to $3.4$ on $\qsf$
and $1.4$ to $2.1$ on $\qnf$. Furthermore, every point cell places over $95\%$ of hits
beyond one straw radius, against $61$ to $74\%$ for the density cells. Within the
density row the target-scaling axis moves the core width by at most a factor of $1.5$,
which the seeds do not resolve. This is consistent with, but no test of,
proposition~\ref{prop:degeneracy}, since the grid's Cartesian widths are along-wire
dominated.

Hyperparameter transport, instead of optimization, excludes the nonlinear scaler,
through an argument that echoes proposition~\ref{prop:schur} at a weaker level. Under a
coordinate-dependent Jacobian, an identical numerical Huber $\delta$ denotes a
different physical distance at every point. Consequently, the loss ceases to represent
a fixed physical statement, and spatial displacements lack a global image. A Gaussian
mixture in scaled units is not a Gaussian mixture in the laboratory frame, so a
recovered covariance returns only through a point-dependent linearization. While
proposition~\ref{prop:schur} excluded all non-conformal affine maps on equivariance
grounds, a coordinate-dependent Jacobian is excluded because it lacks any global linear
part capable of being conformal.

The spreads governing internal grid comparisons belong to the ablation cells
themselves. They reach $9$ to $12\%$ on the core widths and sixty-eighth percentiles,
close to the $11\%$ that table~\ref{tab:seedscatter} gives for the delivered
configuration. Comparing $\score$ is legitimate only within the $\mathrm{zsc}$ column,
as neither point cell carries a dagger; here, the density cell achieves
\SI{3.20 \pm 0.30}{\milli\meter} against point-cell values of $6.619$ and
\SI{8.47}{\milli\meter}, effect sizes of $11$ and $18$ times its two-seed scatter. For
$\qsf$, defined across all cells, the loss-axis gaps exceed the noise by factors of
$5.5$ to $22$. Since one degree of freedom lets these ratios measure size instead of
significance, the conclusion rests on the structural difference, a core under one
objective and none under the other.

Every other section uses the density objective, in the delivered configuration of
appendix~\ref{app:config}.

\section{Hit-level performance}
\label{sec:results}

\subsection{Resolution between two anchors}
\label{sec:results:anchors}

A resolution number in isolation is not interpretable, so we refer the measurement to a
context-free null computed on the same events. Knowing only which straw was hit, a
reconstruction minimizing any loss symmetric about the wire predicts the wire position
of the data-derived wire map, giving a drift-direction residual of
$\pm\impact^{\perp}$. Evaluated on the same events, it gives a root-mean-square
residual of $\SI{1.283}{\milli\meter}$, core fraction $1.00$ and support bounded by
$\SI{2.5}{\milli\meter}$ up to the wire map's own error. An offset uniform on
$[0,\Rstraw]$ would have a root-mean-square of
$\Rstraw/\sqrt{3} = \SI{1.44}{\milli\meter}$. The measured value is lower because the
in-plane offset is smaller than the three-dimensional one
(supplement~\cite{SupplementI}, section 1.1). The width is uncorrected, since the clip
window of $\pm\SI{2.57}{\milli\meter}$ spans the straw.

The measured value is $\scorerho = \SI{1.46 \pm 0.16}{\milli\meter}$ over twelve
independently seeded trainings, with a median of $\SI{1.39}{\milli\meter}$ and a range
of $1.305$ to $\SI{1.783}{\milli\meter}$ (table~\ref{tab:standing}). Since this width
alone does not separate the model from the null, the claim rests on
finding~\ref{res:anchors}.

\begin{figure}[!htbp]
\centering
\includegraphics[width=0.92\linewidth]{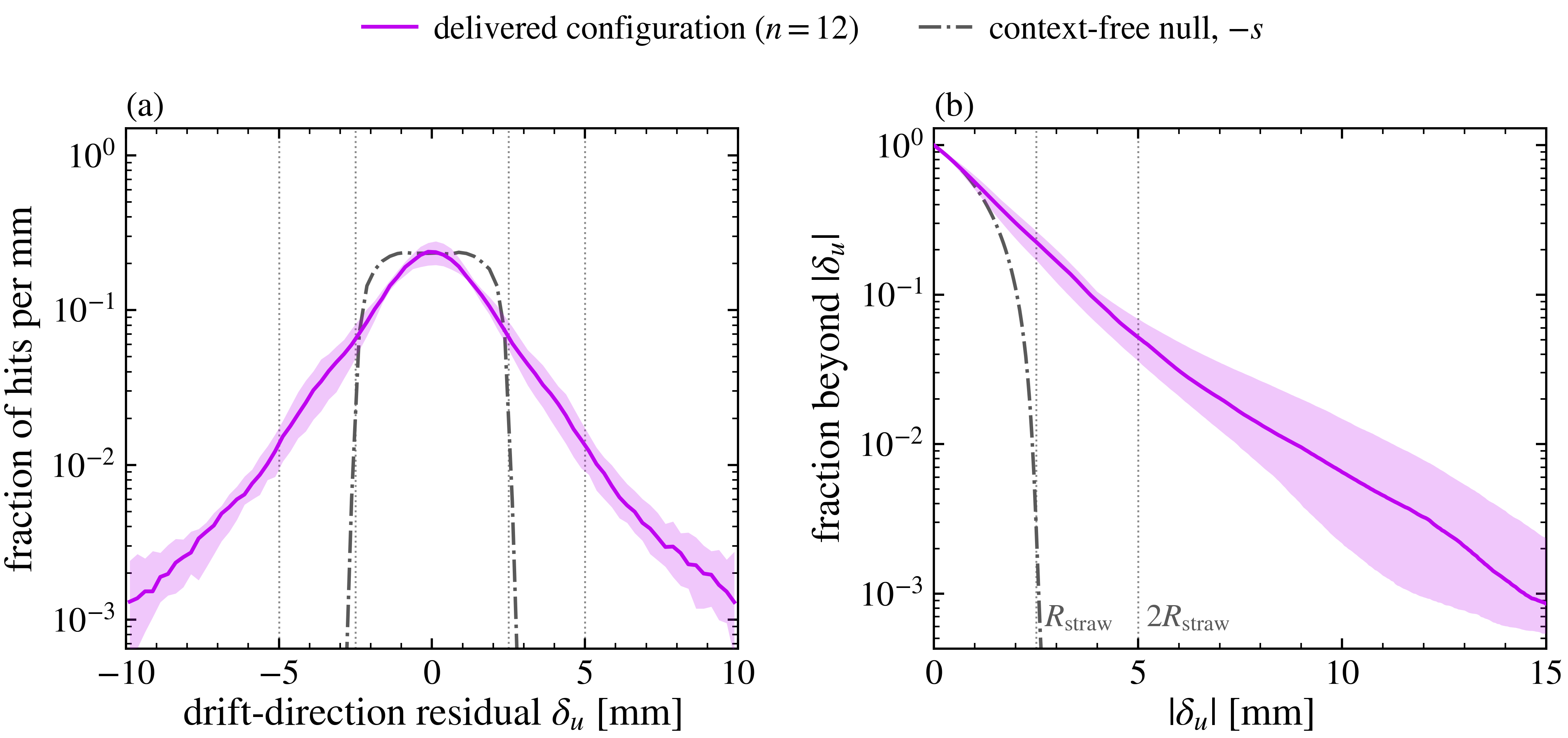}
\caption{Drift-direction residual $\resu$ of the delivered configuration and of the
context-free null, in the wire frame of section~\ref{sec:results:lr}, over all test
hits. The purple line is the median over the twelve seeds, and the band runs from the
lowest seed to the highest. The null involves no training and carries no band.
\textbf{(a)} The density of $\resu$ on a logarithmic scale, in bins of \SI{0.25}
{\milli\meter}. The null's density stays flat out to half the straw radius, falls
towards the wall and all but vanishes beyond the wall. \textbf{(b)} The fraction of
hits beyond $|\resu|$. The null reaches zero at $\Rstraw$, apart from the $0.3\%$ of
hits that the data-derived wire map places outside their straw. Dotted lines mark one
and two straw radii}
\label{fig:residual}
\end{figure}

\begin{finding}[The residual departs from the null in both directions]
\label{res:anchors}
The null cannot produce a core, since its residual stays inside that support, with a
root-mean-square width above $\Rstraw/2$, for which the clip window of
section~\ref{sec:methods:core} retains every hit and the core fraction is $1.00$.
Measured in the wire frame of section~\ref{sec:results:lr}, as the null is, the
delivered core fraction is $0.742 \pm 0.027$ over twelve seeds, close to the $0.748$ of
the polar frame in table~\ref{tab:standing}, so the delivered residual is not the
null's. Nor can the null otherwise pass its support,
$\Rstraw = \SI{2.5}{\milli\meter}$, yet in that frame the delivered ninety-fifth
percentile is $\SI{5.1 \pm 0.4}{\milli\meter}$ and $(5.2 \pm 0.8)\%$ of hits lie beyond
$2\Rstraw = \SI{5}{\milli\meter}$. The residual is therefore inconsistent with the null
in both directions, and the hits beyond $2\Rstraw$, which a misassigned hit displaced
by at most $2\impact^{\perp}$ cannot reach, have another source
(figure~\ref{fig:residual}).
\end{finding}

\begin{figure}[!htbp]
\centering
\includegraphics[width=0.78\linewidth]{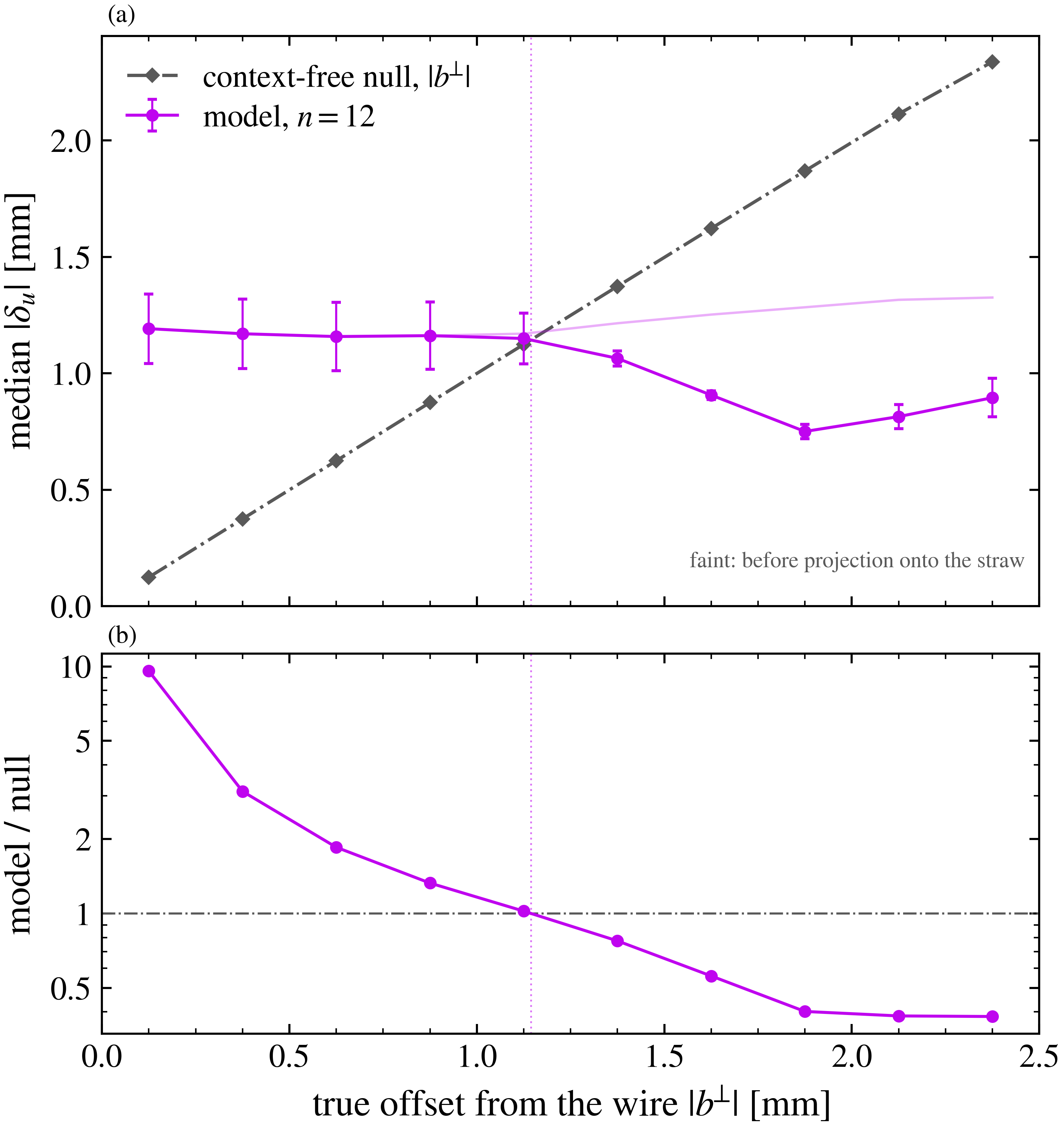}
\caption{Drift-direction residual against the true offset from the wire, over twelve
seeds. \textbf{(a)} Median $|\resu|$, the residual along the drift direction of the
wire frame of section~\ref{sec:results:lr}, in bins of the true offset of the hit from
its wire. Grey is the context-free null, whose residual is $|\impact^{\perp}|$ by
definition. It involves no training and thus carries no error bar. Purple is the
delivered model with each prediction projected onto its own straw using the same
data-derived wire map that defines the null, and faint purple is the same before
projection, the gap being the straw-containment failure of
section~\ref{sec:results:failures}. Error bars are the seed standard deviation.
\textbf{(b)} Model divided by null, on a logarithmic scale. The grey line marks
break-even and the dotted line the crossing at
$\impact^{\perp} = \SI{1.14}{\milli\meter}$}
\label{fig:bprofile}
\end{figure}

The two curves of figure~\ref{fig:bprofile} cross at
$\impact^{\perp} = \SI{1.14}{\milli\meter}$. Closer to the wire the null does better,
because its error shrinks to zero there. Farther out the model does better, and at
$\SI{2.1}{\milli\meter}$ the null's median error is $2.60$ times the model's. The null
has one advantage the model never gets. It is handed the exact position of every wire,
taken from the data-derived wire map. The model must learn those positions from the
identifiers. Averaged over all hits, the two come out roughly even. The model's
projected median of $\SI{1.05 \pm 0.08}{\milli\meter}$ matches the null's
$\SI{1.071}{\milli\meter}$. Its projected root-mean-square and sixty-eighth percentile,
$\SI{1.65 \pm 0.08}{\milli\meter}$ and $\SI{1.58 \pm 0.11}{\milli\meter}$, are larger
than the null's $1.283$ and $\SI{1.466}{\milli\meter}$, similar to the core width by
chance, and without the projection every average favors the null. The model's hits that
land outside their straw and its imperfect wire positions pull these averages up
(section~\ref{sec:results:failures}). The null can do neither, since the straw bounds
its error by construction. The shape of the curve is what separates the two. The null's
error grows in proportion to the offset from the wire, and the model's stays nearly
flat, so the model carries information on the drift radius that the null lacks.
Supplement~\cite{SupplementI}, section 6.4, lists every average seed by seed.

\subsection{How much of the left--right ambiguity is resolved}
\label{sec:results:lr}

The truth record fixes which side of the wire each hit occupies, so reconstructing the
wire frame per panel from the truth positions and projecting onto the drift direction
gives a signed offset for both truth and prediction, the assignment being correct when
the two share a sign. Since the straws within each panel are parallel, the wire
direction defines the principal axis of the straw truth positions, eliminating the need
for geometry input. The resulting frame is unbiased to $\SI{0.002}{\milli\meter}$ and
successfully resolves all 213 panels that register test hits, out of the 216 in the
tracker.

A plain count of hits on the correct side weights a hit beside its wire like a hit at
the wall. A wrong side displaces a hit by the lobe separation $2\impact^{\perp}$ of
equation~\eqref{eq:doublet}, so a misassignment beside the wire costs almost nothing.
Pricing each misassignment by its squared lobe separation gives the cost-weighted
fraction of hits on the correct side,
\begin{equation}
\Acost = 1 - \frac{\sum_{i \in \mathrm{mis}}(2\impact_{i}^{\perp})^{2}}
                  {\sum_{i}(2\impact_{i}^{\perp})^{2}} ,
\label{eq:costacc}
\end{equation}
with the upper sum over the misassigned hits. Because each weight depends on the truth
alone and is invariant under the reflection, a reconstruction that reads one straw at a
time still scores close to $\SI{50}{\percent}$, as it does under the plain count
(supplement~\cite{SupplementI}, section 4.4).

\begin{figure}[!htbp]
\centering
\includegraphics[width=0.75\linewidth]{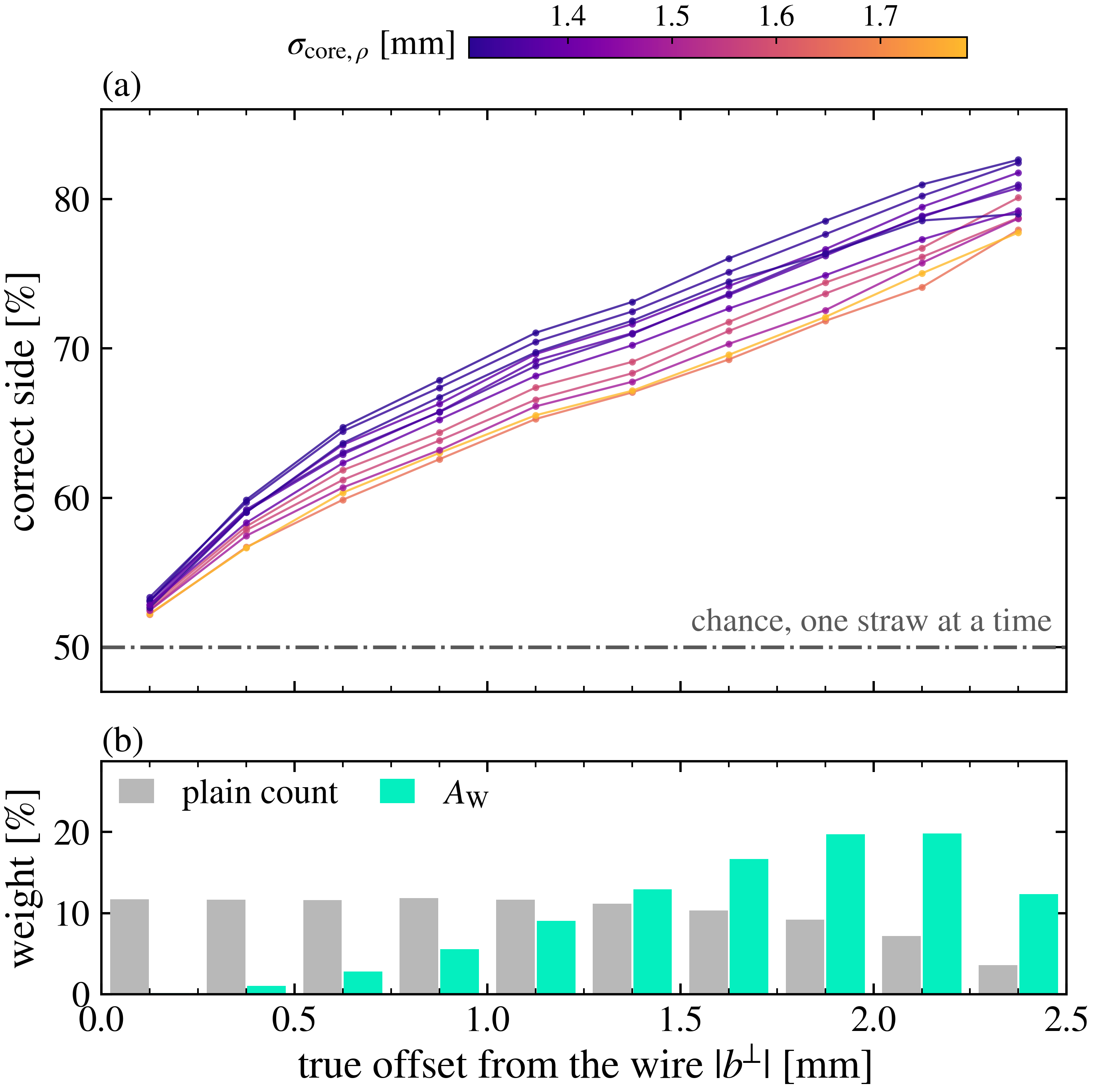}
\caption{Correct-side assignment against the true offset $|\impact^{\perp}|$ from the
wire, in bins of \SI{0.25}{\milli\meter} over the $471\,645$ test hits. \textbf{(a)}
One line per training, colored by its drift-direction core width $\scorerho$. Every run
rises monotonically, and runs with wider cores tend to lie lower. The dash-dotted line
marks the $50\%$ that any reconstruction reading one straw at a time achieves. Near the
wire the rate floors at $50\%$ with no physical content, since a misassigned hit is
displaced by $2\impact^{\perp}$, which vanishes there. \textbf{(b)} The share of each
bin in the two averages of the curves above. The plain count weights every hit alike.
$\Acost$ weights each hit by $(2\impact^{\perp})^{2}$, so its share grows with the
offset up to \SI{2.25}{\milli\meter} and drops in the last bin, where the population
thins. Both shares depend on the truth sample alone}
\label{fig:driftside}
\end{figure}

\begin{finding}[Misassignment persists at every offset from the wire]
\label{res:lr}
Over the twelve-seed ensemble the model reaches $\Acost = \SI{73.4 \pm 2.0}{\percent}$
on the hits inside the straw. By plain count it places $\SI{66.7 \pm 1.7}{\percent}$ of
all hits on the correct side of the wire. Any reconstruction built from a single
straw's readout is correct with probability close to $\SI{50}{\percent}$ under either
measure, since the conditional law of equation~\eqref{eq:z2sym} is nearly symmetric, so
the excess is drawn from the other hits of the event. The rate rises monotonically with
the true offset from the wire in every seed, from $\SI{52.8 \pm 0.4}{\percent}$ in the
first $\SI{0.25}{\milli\meter}$ to $\SI{80.0 \pm 1.7}{\percent}$ in the last. Even at
$\impact^{\perp} \approx \SI{2.4}{\milli\meter}$, where the two hypotheses lie farthest
apart, one hit in five is misassigned, so the network does not fail only where the
measurement is marginal. Figure~\ref{fig:driftside} draws every run.
\end{finding}

How often may the network choose the wrong side? A misassigned hit is displaced by
$2\impact^{\perp}$, so a misassigned fraction $\qmis$ adds
$\qmis\,\mathbb{E}[(2\impact^{\perp})^{2} \mid \mathrm{mis}]$ to the second moment of
the drift-direction residual about zero. Over the misassigned hits of the delivered
model that mean is $\SI{5.22}{\milli\meter\squared}$, below the
$\SI{6.59}{\milli\meter\squared}$ of all hits, because misassignment concentrates near
the wire (supplement~\cite{SupplementI}, section 4.4). A residual of total width $W$
therefore needs $\qmis < W^{2}/5.22$, so $\qmis < 19\%$ for
$W = \SI{1.00}{\milli\meter}$ and $\qmis < 5\%$ for $W = \SI{0.50}{\milli\meter}$.
Equation~\eqref{eq:costacc} expresses the same budget as a fraction,
$1 - \Acost = \qmis\,\mathbb{E}[(2\impact^{\perp})^{2} \mid \mathrm{mis}]
/\mathbb{E}[(2\impact^{\perp})^{2}]$.

Read as a second moment, the Mu2e requirement carried into the transverse plane in
section~\ref{sec:methods:transfer}, $\sperp^{\mathrm{req}} = \SI{0.898}{\milli\meter}$,
gives $\qmis < 15\%$, and interpolating the two lowest rows of table~\ref{tab:oracle}
linearly in variance, training by training, gives $\qmis < (8.7 \pm 3.5)\%$. Both are
necessary conditions only, since each assumes every other error away, and against a
measured $\qmis = 33.3\%$, \emph{meeting the momentum requirement demands a left--right
misassignment rate below about $9$ to $15\%$}.

These caps need two cautions. First, they bound the total second moment of the residual
instead of the width of its clipped core. At present the misassigned hits add
$\qmis \times 5.22 = \SI{1.74}{\milli\meter\squared}$ to that moment, against a mean
$\mathrm{RMS}_{\rho}^{2}$ of $\SI{35}{\milli\meter\squared}$ over the twelve trainings,
so other errors dominate the total and the cap does not yet bind. Second, the
misassigned hits are not the hits outside the core. A hit misassigned at small
$\impact$ lands inside the core, so the misassigned fraction, $33.3\%$, and the share
outside the core, $25.2\%$, count different hits.

\subsection{Failure modes}
\label{sec:results:failures}

\paragraph{Catastrophic failures are event-clustered.}
Hits with $r_{2D} > \SI{50}{\milli\meter}$ make up $(0.096 \pm 0.007)\%$ of the sample.
Over the twelve seeds the test set holds $9.4 \pm 1.8$ events with six or more such
hits, where independent draws would produce one such event in millions of test sets
(supplement~\cite{SupplementI}, section 5.2). Independence likewise expects
$439 \pm 30$ single-outlier events against $178 \pm 8$ observed. A deficit of
singletons with an excess of multiples points not to a heavy tail but to a second
population in which entire tracks fail together, a correlated failure that a per-hit
likelihood cannot capture.

\paragraph{One hit in four or five lands outside its own straw.}
Projecting each prediction onto the drift direction of its own panel, $23.8 \pm 3.5\%$
of hits fall outside their straw. The excess beyond the wall has a median of
$\SI{1.11 \pm 0.10}{\milli\meter}$ and a ninety-fifth percentile of
$\SI{6.4 \pm 1.3}{\milli\meter}$, so the population is mostly marginal with a small
catastrophic tail. This is distinct from the drift sign, since a hit flipped at
$\impact^{\perp} = \SI{2}{\milli\meter}$ lands at $\SI{-2}{\milli\meter}$ and stays
inside. Clipping the prediction back onto its own straw needs that straw's wire line,
here from the same data-derived wire map that defines the null. It requires no
retraining and reduces the drift-direction residual rms by a factor of $2.3$ to $4.8$.

\paragraph{The implied wire positions carry a sub-millimeter error.}
Since the network is never given a wire, each straw's wire position is implicit in its
predictions. Taken as the median predicted offset over the straw's hits, these
positions scatter by $\SI{0.84 \pm 0.09}{\milli\meter}$ rms, against
$\SI{0.34}{\milli\meter}$ for the same median over the true offsets. An error
independent from hit to hit would average down along a track. Propagated through each
event's fit, this one has $1.74 \pm 0.33$ times that variance, above one in all twelve
seeds, so part of it is shared along the track (supplement~\cite{SupplementI}, section
3.1). Finally, the longest one percent of all events fit a single circle in $1437$ of
$1446$ cases, so they are tracks that re-enter the tracker instead of merged ones, and
they stay in the sample (supplement~\cite{SupplementI}, section 3.2).

\subsection{Weighting the circle fit by the predicted covariance}
\label{sec:results:sigma}

A downstream track fit consumes the predicted covariance as a per-hit weight. If
$\Sigma_{i}$ marked the hits the network gets wrong, weighting the circle fit by
$\Sigma_{i}^{-1}$ would improve momentum resolution. Because it does not, the momentum
numbers in tables~\ref{tab:standing} and~\ref{tab:oracle} come from the unweighted fit.
The circle fit refines an algebraic seed~\cite{Kasa:1976} via Gauss--Newton
minimization of $\sum_{i} w_{i} d_{i}^{2}$, where
$d_{i} = \|\mubar_{i} - \vec{c}\| - R$ and the circle-fit weight takes the form
\begin{equation}
w_{i} = \frac{1}{\hat{n}_{i}^{\top}\Sigma_{i}\hat{n}_{i} + \sMS^{2}},
\label{eq:weight}
\end{equation}
with $\Sigma_{i}$ denoting the hit's mixture covariance after dropping components of
weight below $10^{-3}$ and $\hat{n}_{i}$ denoting the normal to the fitted circle at
the hit (supplement~\cite{SupplementI}, sections 4.3 and 5.3). Including the
multiple-scattering term $\sMS = \SI{2.21}{\milli\meter}$, set at the single-circle
floor of supplement~\cite{SupplementI}, section 3.2, covariance weighting gains
$\SI{-0.5 \pm 0.7}{\percent}$ across the twelve seeds (standard error), a gain being
the fractional reduction of $\score(\dpT)$. Per-seed gains span $-4.3$ to $+3.4\%$,
with five positive, so the ensemble does not resolve a net effect. Because both values
compare two fits of the same training, the seed spread of $\sdpT$ cancels, and the
spread of the per-seed differences sets the uncertainty.

Optimizing $\sMS$ per seed fails to rescue the weighting, improving resolution by only
$\SI{1.1 \pm 1.2}{\percent}$ (standard deviation), spanning $-0.3$ to $+3.9\%$.
Selecting and scoring the optimum on the same events further overstates this gain.
Moreover, the optimal $\sMS$ fails to reproduce, scattering from $0$ to
$\SI{8}{\milli\meter}$ across the twelve seeds with three terminating at the scan
boundary. A region this flat says more through its shape than through its minimum.

A robust fit, the Huber M-estimator of supplement~\cite{SupplementI}, section 4.3, does
no better. Across the twelve seeds every Huber constant improves the resolution by less
than $1\%$, and the bias moves by at most $\SI{0.025}{\MeVc}$ along the scan against
biases of $0.31$ to $\SI{0.63}{\MeVc}$, which rules out a least-squares artifact.
Section 6.6 of the supplement draws both scans for every seed.

Weighting by $\Sigma_{i}$ also degrades the drift-direction-only row of
table~\ref{tab:oracle}, besides the straw-projected row of
finding~\ref{res:antiweight}. Both rows take the along-wire coordinate from truth. The
predicted along-wire variance, which describes a real error in the delivered fit, then
down-weights hits for an error they no longer carry. Restricted to the drift direction,
the weight improves the drift-direction-only row by $8 \pm 6\%$ at
$\sMS = \SI{1}{\milli\meter}$ and by $11 \pm 5\%$ at $\SI{2.21}{\milli\meter}$, in
every seed at the larger value. The drift width thus flags hits that leave their straw
but not misassigned ones, even on the $4$ to $19\%$ of hits whose $\Sigma_{i}$ keeps a
second component. Such weights cost resolution, since a fit whose weights are
independent of its errors has a variance scaling as $1/N_{\mathrm{eff}}$ with
$N_{\mathrm{eff}} = \big(\sum_{i} w_{i}\big)^{2} / \sum_{i} w_{i}^{2} \leq N$.

\begin{finding}[The predicted covariance does not encode misassignment]
\label{res:antiweight}
Inverse-covariance weighting of the circle fit on the straw-projected row of
table~\ref{tab:oracle} degrades $\score(\dpT)$ by a factor of $1.41 \pm 0.09$ at
$\sMS = \SI{1}{\milli\meter}$ in all twelve seeds, mostly through along-wire variance.
Its drift-direction part alone moves the ratio of weighted to unweighted resolution
from $1.10 \pm 0.08$ at that value to $0.98 \pm 0.04$ at
$\sMS = \SI{2.21} {\milli\meter}$, a mean gain of $2.1\%$ with a standard error of
$1.1\%$. Twelve seeds do not resolve that gain. It falls far short of the factor
$1.97 \pm 0.24$ that the true sign buys. The delivered covariance therefore does not
encode the left--right misassignment.
\end{finding}

\section{Discussion}
\label{sec:discussion}
Table~\ref{tab:standing} collects the state of the reconstruction.

\subsection{Origin of the momentum requirement gap}
\label{sec:discussion:gap}

\begin{table}[!htbp]
\centering\small
\caption{The reconstruction in the delivered configuration. Every entry above the
reference points is a mean and standard deviation over twelve independently initialized
trainings (section~\ref{sec:methods:uncertainty}), whose relative spreads are collected
in table~\ref{tab:seedscatter}. The notes add the median and range of the twelve for
the headline quantities. The momentum core and the bias share the value $0.63$ at
opposite ends of their ranges, by coincidence}
\label{tab:standing}
\begin{tabular}{l c l}
\toprule
quantity & value & note \\
\midrule
\multicolumn{3}{l}{\textit{Drift direction}} \\
$\scorerho$   & $\SI{1.46 \pm 0.16}{\milli\meter}$
    & median $1.39$, range $1.305$--$1.783$ \\
$\mcorerho$   & $\SI{-0.07 \pm 0.31}{\milli\meter}$ & mean not resolved \\
$\qsfrho$     & $\SI{1.81 \pm 0.12}{\milli\meter}$  & \\
$\qnfrho$     & $\SI{4.6 \pm 0.5}{\milli\meter}$  & \\
$\mathrm{RMS}_{\rho}$ & $\SI{5.7 \pm 1.5}{\milli\meter}$ & \\
core fraction & $0.748 \pm 0.027$
    & clip window of section~\ref{sec:methods:core} \\
\addlinespace
\multicolumn{3}{l}{\textit{Wire direction}} \\
$\scorephi$   & $\SI{3.4 \pm 0.6}{\milli\meter}$
    & median $3.28$, range $2.747$--$4.619$ \\
$\mcorephi$   & $\SI{-0.07 \pm 0.19}{\milli\meter}$ & mean not resolved \\
$\qsfphi$     & $\SI{4.4 \pm 0.5}{\milli\meter}$  & \\
$\qnfphi$     & $\SI{10.3 \pm 0.9}{\milli\meter}$ & \\
$\mathrm{RMS}_{\varphi}$ & $\SI{6.9 \pm 0.6}{\milli\meter}$ & \\
\addlinespace
\multicolumn{3}{l}{\textit{Combined}} \\
$\mathrm{RMS}_{2D}$ & $\SI{9.0 \pm 1.4}{\milli\meter}$ & \\
anisotropy $\scorephi/\scorerho$ & $2.34 \pm 0.26$ & \\
tail fraction ($r_{2D} > \Rstraw$) & $0.62 \pm 0.04$ & \\
coverage, $39$ and $68\%$ levels & $(40 \pm 4)$, $(65 \pm 5)\%$
    & covariance ellipse, section~\ref{sec:bought:timing} \\
coverage, $95$ and $99\%$ levels & $(90.0 \pm 3.2)$, $(96.4 \pm 1.4)\%$ & \\
\addlinespace
\multicolumn{3}{l}{\textit{Momentum}} \\
$\sdpT$ core, unweighted & $\SI{0.77 \pm 0.09}{\MeVc}$
    & median $0.76$, range $0.63$--$0.89$ \\
$\dpT$ bias   & $\SI{0.47 \pm 0.11}{\MeVc}$
    & median $0.47$, range $0.31$--$0.63$ \\
\addlinespace
\multicolumn{3}{l}{\textit{Reference points}} \\
transverse requirement & $\leq \SI{0.1417}{\MeVc}$
    & section~\ref{sec:methods:transfer} \\
multiple-scattering floor & $\SI{2.21}{\milli\meter}$ & for a circle fit, not a hit \\
context-free null (section~\ref{sec:results:anchors})
    & $\SI{1.283}{\milli\meter}$ rms & uncorrected; core fraction $1.00$ \\
\bottomrule
\end{tabular}
\end{table}

Read backwards, equation~\eqref{eq:transfer} turns the transverse requirement into
$\sperp^{\mathrm{req}} = \SI{0.898}{\milli\meter}$ (section~\ref{sec:methods:transfer})
and the measured $\SI{0.77 \pm 0.09}{\MeVc}$ into an effective Gaussian width
$\sperpeff = \SI{4.9 \pm 0.6}{\milli\meter}$, an extrapolation, since
equation~\eqref{eq:transfer} is verified only to $\SI{3}{\milli\meter}$. That width is
the error along the track normal, which mixes the drift and wire directions, so it is
not a width of the drift-direction residual alone. Since the transfer is linear the
momentum ratio is a ratio of widths, and it factorizes by inserting the drift-direction
core width between the two,
\begin{equation}
\frac{0.7707}{0.14167} = \frac{\sperpeff}{\sperp^{\mathrm{req}}}
 = \underbrace{\frac{\sperpeff}{\scorerho}}_{\text{beyond the drift core}} \times
   \underbrace{\frac{\scorerho}{\sperp^{\mathrm{req}}}}_{\text{drift core}}
  = \frac{4.884}{1.4584} \times \frac{1.4584}{0.8978}
 = 3.349 \times 1.624 = 5.44 .
\label{eq:gap}
\end{equation}
The first factor collects everything by which the error the fit responds to exceeds the
drift-direction core, and table~\ref{tab:oracle} shows its largest part to be the
along-wire error projected onto the track normal, a factor of $2.55 \pm 0.29$. The
second says the drift-direction core is $1.62 \pm 0.18$ times wider than the
requirement permits. Because a pitch error only lowers the ceiling, the gap of
$5.4 \pm 0.6$ is a lower bound for this unweighted circle fit. Across the twelve
trainings the gap runs from $4.4$ to $6.3$. The first factor varies by $8\%$ between
trainings, and the second shares the $11\%$ spread of the core width. The first factor
is not outlier contamination that a robust estimator could remove, as the Huber scan of
section~\ref{sec:results:sigma} shows.

\subsection{The cost of ambiguity}
\label{sec:discussion:oracle}

Which failures of the reconstruction produce the two factors of
equation~\eqref{eq:gap}? We fitted each event four times with the same circle fitter,
repairing one more aspect of the prediction at each step (table~\ref{tab:oracle}), so
the ratio of two neighboring rows prices one failure.

\begin{table}[!htbp]
\centering\small
\caption{Momentum resolution of a circle fit to the same $14\,492$ events under four
treatments of the drift direction. The coordinate along the wire is the truth value in
every row but the first, so the last three rows form an ablation of the drift
direction. All four rows come from one benchmark, and row 1 differs from the momentum
core of table~\ref{tab:standing}, a separate implementation of the same unweighted
circle fit, by at most $3.2\%$ per seed. Errors are the spread over the twelve
trainings. Each cost is the ratio of two rows, formed in every training and then
averaged}
\label{tab:oracle}
\begin{tabular}{l c l}
\toprule
treatment of the drift direction
    & $\score(\dpT)$ [\si{\MeVc}] & cost of the step above \\
\midrule
delivered two-dimensional prediction & $0.77 \pm 0.09$ & \\
drift-direction error only           & $0.30 \pm 0.05$
    & along-wire error, $(2.55 \pm 0.29)\times$ \\
projected onto its own straw         & $0.216 \pm 0.033$
    & containment, $(1.41 \pm 0.11)\times$ \\
sign taken from truth                & $0.109 \pm 0.006$
    & left--right selection, $(1.97 \pm 0.24)\times$ \\
\bottomrule
\end{tabular}
\end{table}

The final step isolates the drift ambiguity. Taking the sign from truth has no effect
other than adding one bit per hit. The predicted magnitude, the straw projection and
the along-wire coordinate stay as they were. The improvement that bit buys, a factor of
$1.97 \pm 0.24$ averaged over the twelve trainings, is therefore what the left--right
ambiguity costs this pipeline. The same step cuts the seed scatter from $0.033$ to
$\SI{0.006}{\MeVc}$, so side selection is as unstable as it is costly. The containment
factor of the same table, $1.41 \pm 0.11$, equals the unrelated weighting penalty of
finding~\ref{res:antiweight} by chance.

Interpreting the factor $1.97$ requires three cautions. It reflects what the model
would deliver under a resolver it does not have, and the $\SI{0.109}{\MeVc}$ of its
last row does not show that such a resolver would meet the $\SI{0.1417}{\MeVc}$
transverse requirement, since both rows take the along-wire coordinate from truth.
Because it prices the ambiguity for these predicted magnitudes, $1.97$ is a property of
the pipeline instead of the ambiguity.

\subsection{Shortcomings of the present formulation}

Classical reconstruction localizes the unsigned drift radius to
$\SI{0.17}{\milli\meter}$ on cosmic-ray tracks in a prototype plane with straws and
electronics of the same design~\cite{Mu2e:tracker}, and resolves the sign in the fit.
That figure is not comparable to $\scorerho$. Instead, by showing that the readout
carries the information, it marks this pipeline as inference-limited. The three
obstacles below build on that premise.

First, left--right misassignment is a failure in the drift direction, at a measured
$\qmis = 33.3\%$ (finding~\ref{res:lr}) and a momentum cost of $1.97 \pm 0.24$
(table~\ref{tab:oracle}). This is a selection failure. Although the minimizer of the
per-hit likelihood would select sides as well as the event allows, a per-hit objective
cannot reward the joint consistency of hits, from which classical reconstruction draws
the sign.

Second, the hits of a track share part of their error
(section~\ref{sec:results:failures}). Shared error survives a downstream fit at full
amplitude, while independent error of the same size averages down. A per-hit likelihood
cannot distinguish between them because its expectation depends only on each hit's
marginal law. The companion paper introduces an event-level objective to measure the
coherent part.

Third, catastrophic failures are event-clustered (section~\ref{sec:results:failures}),
so whole tracks fail together.

The drift-direction ablation of table~\ref{tab:oracle}, the error shared along a track,
and equation~\eqref{eq:z2sym} thus meet in one obstacle, the joint consistency of hits
that a per-hit objective cannot reward.

The largest single factor of table~\ref{tab:oracle}, the along-wire error, is none of
these. It is a resolution problem in its own right, which the companion paper takes up.

\section{Conclusions}
\label{sec:conclusions}

\begin{enumerate}
\item \textbf{The transformation laws of the observation and target spaces dictate
which levers can resolve which symmetries in any experiment.} The representation can
quotient out an action that moves only the observation. For the $\tzero$ translation
the maximal invariant $(t^{\mathrm{cal}}, t^{\mathrm{hv}}) \mapsto (\ttil, \dt)$
discards at most $0.06$~nats per hit inside the live gate, away from its edges.
Measured over twelve trainings of each representation, it narrows the core width along
the drift direction by $(9.7 \pm 3.5)\%$ and halves the hits reconstructed more than
$\SI{50}{\milli\meter}$ from their true position, both resolved. An action that moves
only the target while turning each event into an equally likely new one imposes on
$p(y \mid \vec{x})$ a symmetry that survives every reparameterization of input or
target. The $3\times3$ ablation agrees with placing the drift reflection in this second
case. Its objective axis decides whether a resolvable core exists. Its target-scaling
axis moves the density row's core width by an unresolved factor of at most $1.5$.

\item \textbf{The left--right ambiguity imposes on this reconstruction a measured
drift-direction cost that its delivered density does not encode.} With each hit
weighted by the squared displacement that a wrong side would cause, the reconstruction
places $\SI{73.4 \pm 2.0}{\percent}$ of hits on the correct side of the wire. Direct
counting against truth places $\SI{66.7 \pm 1.7}{\percent}$ there. Selection fails at
every offset from the wire and misplaces one hit in five even where the two hypotheses
lie farthest apart. Supplying only the sign from truth in the drift-direction ablation
improves the momentum resolution by a factor of $1.97 \pm 0.24$. Weighting the
straw-projected circle fit by the predicted drift-direction width gains an unresolved
$2\%$.
\end{enumerate}

Given no wire position, geometry file or alignment constant as input, the
reconstruction reaches $\scorerho = \SI{1.46 \pm 0.16}{\milli\meter}$ over twelve
independently seeded trainings, with a median of $\SI{1.39}{\milli\meter}$. The
residual of the context-free null grows in proportion to the offset from the wire,
while the residual of this reconstruction stays nearly flat. That difference of shape
decides a comparison on which the integrated widths disagree. The reconstruction's
hit-error contribution to the transverse-momentum resolution exceeds what the Mu2e
requirement permits by a factor of $5.4 \pm 0.6$, a lower bound, and by $4.4$ to $6.3$
across the trainings. The error along the wire supplies the largest part of that
contribution. We quote comparisons between models against the run-to-run scatter of
section~\ref{sec:bought:seeds}. The delivered core widths and quantiles reproduce to
$7$ to $16\%$, and the root-mean-square residuals to $9$ to $26\%$. The companion paper
takes up the structure this reconstruction recovers without ever being given a geometry
and the coherent error beyond the reach of a per-hit likelihood.

\appendix

\section{Configuration}
\label{app:config}

Table~\ref{tab:config} gives the principal settings.

\begin{table}[!htbp]
\centering\small
\caption{The delivered configuration, used for every run unless stated otherwise}
\label{tab:config}
\begin{tabular}{l p{0.62\textwidth}}
\toprule
Architecture & embeddings $\to$ projection ($512$) $\to$ BiLSTM
               ($256$) $\to$ $5$ transformer blocks $\to$ FFN head \\
Continuous features & $\ttil$, $\dt$, $\ToT^{\mathrm{cal}}$, $\ToT^{\mathrm{hv}}$ \\
Indexing & plane embedding ($37$) $+$ joint \uid table ($32$),
           $\mathcal{N}(0,1)$ initialization \\
Target map & one $z$-score scaler fit on $x$, applied to both coordinates \\
Head & mixture density, $\Kcomp = 10$, full $2\times2$ Cholesky \\
Loss & per-hit likelihood only \\
Seeds & $\{0,\dots,11\}$, each fixing the initialization and shuffle order \\
$\sfloor$ & geometric annealing from $6.90$ to $\SI{0.05}{\milli\meter}$,
            held flat through the LR warmup and landing at epoch $60$ \\
Schedule & batch size $128$, at most $200$ epochs,
           early-stopping start $= 81$, patience $= 30$, $\min\Delta = 0$ \\
Optimizer & Adam, $3\times10^{-4}$, $20$-epoch LR warmup, gradient-norm clip
            $0.8$, LR halved after an $8$-epoch plateau in validation NLL,
            floor $10^{-7}$ \\
Checkpointing & gated on a stationary objective
                (section~\ref{sec:model:optim}) \\
Decoding & prior-weighted mixture mean $\sum_{k}\pi_{k}\vec{\mu}_{k}$ \\
Size and training & $13.5$ million parameters;
    $5$\,h per seed; NVIDIA GeForce RTX 3080 \\
\bottomrule
\end{tabular}
\end{table}

\FloatBarrier
\section*{Data and code availability statement}

The simulated datasets analyzed in this work were produced by the Mu2e collaboration.
These datasets and the code used in this work are not publicly available at this time.

\acknowledgments

We thank the Mu2e collaboration for producing and sharing the simulation samples used
in this work and for their feedback, and Bertrand Echenard in particular for 
streamlining file transfer to our team.

This document was prepared using the resources of the Fermi National Accelerator
Laboratory (Fermilab), a U.S. Department of Energy, Office of Science, Office of High
Energy Physics HEP User Facility. Fermilab is managed by Fermi Forward Discovery Group,
LLC, acting under Contract No. 89243024CSC000002.
The University of Minnesota authors and C.E.K. were supported by the U.S. Department of 
Energy, Office of Science, Office of High Energy and Nuclear Physics, under Award 
Numbers \mbox{DE-SC0012069} and \mbox{DE-SC0011925}, respectively. C.E.K. was also 
supported by the Troesh Postdoctoral Fellowship at the California Institute of 
Technology.

M.F.S. wrote the core reconstruction pipeline by hand in \TensorFlow from 2023 and 
later ported it to \PyTorch. During the preparation of this work, the authors used 
Claude (Anthropic) and Gemini (Google), generative AI models, to improve the phrasing 
and readability of the manuscript, to draft revisions, and to write analysis scripts 
for several of the reported checks. The authors reviewed and verified all such outputs 
and take full responsibility for the content of the publication.

\bibliographystyle{JHEP}
\bibliography{references}
\end{document}